\documentclass[letterpaper]{article} 
\usepackage{aaai2027}  
\usepackage[hyphens]{url}  
\usepackage{graphicx} 
\usepackage{natbib}  
\usepackage{caption} 
\usepackage{algorithm}
\usepackage{algorithmic}

\usepackage{fvextra,tabularx,booktabs,multirow,amssymb,enumitem,float}
\usepackage{newfloat}
\usepackage{listings}
\DeclareCaptionStyle{ruled}{labelfont=normalfont,labelsep=colon,strut=off} 
\floatstyle{ruled}
\newfloat{listing}{tb}{lst}{}
\floatname{listing}{Listing}

\usepackage{booktabs}

\title{SCOPE: LLM-Driven Scenario Simulation for AI Impact Assessment}
\author{
    Yuna Park,
    Seunggeun Lee\textsuperscript{*},
    Heejin Kim\textsuperscript{*}
}

\affiliations{
    Graduate School of Data Science, Seoul National University\\
    qkrdbsk0713@snu.ac.kr, lee7801@snu.ac.kr, 
    kheejin@snu.ac.kr\\
    \textsuperscript{*}Corresponding authors
}

\begin{document}

\maketitle

\begin{abstract}
AI Impact Assessment (AIIA) has become central to trustworthy AI governance, yet remains difficult to operationalize at scale. We introduce SCOPE, an LLM-assisted framework for scenario-based AIIA that integrates document reasoning, taxonomy-grounded event generation,  simulation, and criteria-based impact reporting. Rather than generating assessments directly from source materials describing the AI system, SCOPE simulates how events arising within an AI system's workflow can propagate through operational processes and produce broader ethical and social impacts. We evaluate SCOPE across four AI systems in child welfare, industrial safety, generative AI, and business support. SCOPE identifies a broader range of impacts and affected stakeholders than approaches that generate reports or scenarios directly from system documentation. A comparison with a version of SCOPE that does not use simulation further shows that simulation helps reveal downstream consequences and indirectly affected stakeholder groups. In a separate human evaluation on two public-sector systems, 28 evaluators trained in AI ethics and impact assessment prefer SCOPE over direct report generation in 86\% of Thoroughness and 82\% of Practical Usefulness judgments. By generating inspectable scenarios and identifying affected stakeholders, SCOPE supports human-led AIIA without replacing human judgment. 
\end{abstract}


\section{Introduction}

Artificial intelligence (AI) systems are increasingly deployed in high-stakes domains such as education, employment, finance, healthcare, and law enforcement, where their outputs can affect individual rights, public interests, and institutional accountability. Recent regulatory and policy frameworks have adopted AI Impact Assessment (AIIA) as a key mechanism for trustworthy AI governance, requiring or recommending assessment for high-risk or high-impact systems~\cite{actonai2026, eu_ai_act_article27, oecd2019aiprinciples, unesco2022ethicsai}. AIIA asks organizations to examine how AI systems may affect various stakeholders across the AI lifecycle, from data collection and model development to deployment, operation, and monitoring.

Despite its regulatory importance, AIIA remains difficult to operationalize, creating a practical compliance burden for responsible AI developers and deployers. They must identify affected stakeholders, anticipate intended and unintended impacts, and evaluate those impacts against ethical, legal, technical, and domain-specific criteria. These impacts are often not evident from source materials describing the AI system alone, but emerge through interactions among data, model outputs, human decisions, organizational procedures, and affected parties. Conducting such an assessment is labor-intensive and requires coordinated technical, ethical, legal, and domain expertise that many organizations, especially Small and Medium-Sized Enterprises (SMEs) and AI developers with limited resources, may lack~\cite{startupall2025ai}. These barriers have motivated interest in digital tools for supporting impact assessment.


Large language models (LLMs) offer a promising basis for supporting key stages of the AIIA workflow. Several steps align closely with NLP capabilities, including structured extraction from system descriptions, event and scenario generation, stakeholder-interaction modeling, and criteria-based assessment. Existing LLM-based approaches, however, address only parts of the broader task. Red-teaming focuses primarily on failure modes and misuse cases, while LLM-based social simulation typically assumes predefined agents, environments, and interaction rules. AIIA requires a system-specific setting in which workflows, entities, operational contexts, and affected stakeholders are derived from source materials, and in which their interactions are connected to structured ethical impact analysis.

\begin{figure*}[t]
    \centering
    \includegraphics[width=\linewidth]{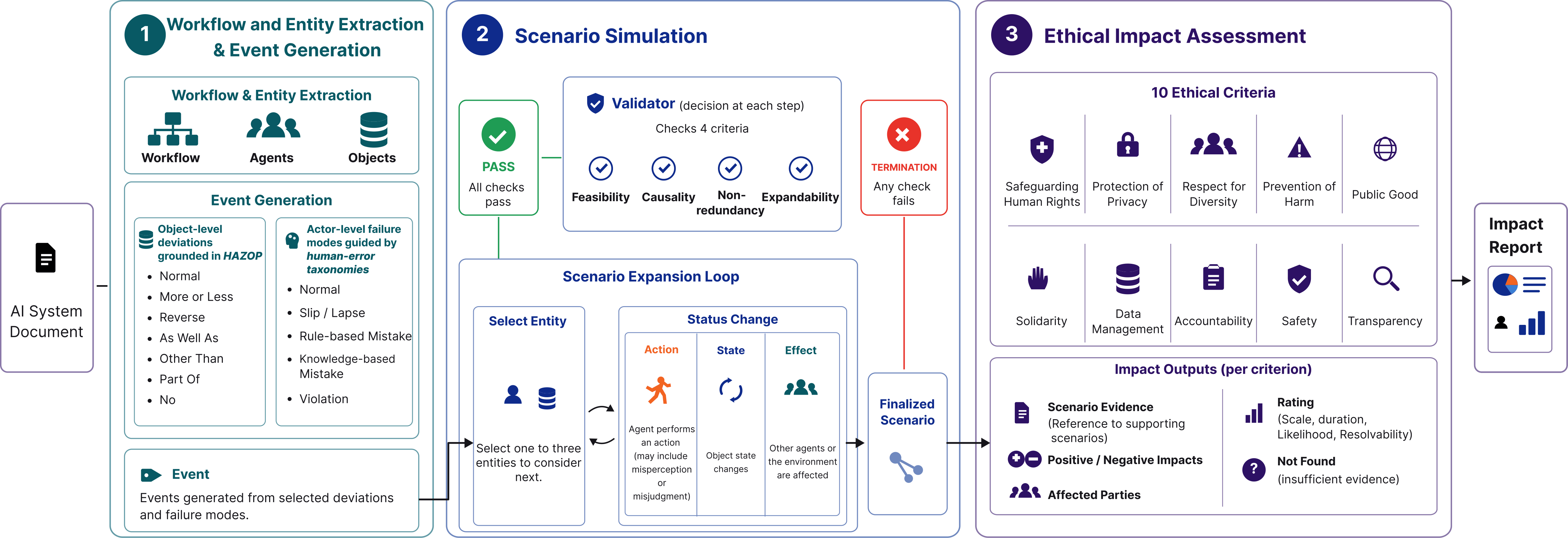}
    \caption{Overview of the SCOPE Framework.}
    \label{fig:framework}
\end{figure*}

To address this gap, we introduce \textbf{SCOPE}, a Scenario-based Operational Pipeline for Ethics Impact Assessment. SCOPE is an LLM-assisted framework that explores an AI system's potential societal impacts across operational scenarios (Figure~\ref{fig:framework}). Rather than generating an assessment report directly from source materials, SCOPE uses extracted workflows and object- and actor-level events as simulation seeds. It then iteratively expands those events into validated scenarios before using them to produce impact reports. This design structures AIIA around system workflows, operational events, entity changes, and their broader consequences.

The pipeline extracts workflows and entities from source documents and generates events from two complementary sources: object-level deviations grounded in Hazard and Operability (HAZOP) study and actor-level failure modes guided by human-error. Each event initiates an iterative simulation in which agents, objects, and affected parties undergo observable changes represented as actions, states, or effects. A separate LLM-based validator evaluates each proposed change for feasibility, causal coherence, non-redundancy, and expandability. Finalized scenarios are then assessed against ten ethical criteria to produce a structured report containing positive and negative impacts, affected stakeholders, supporting scenarios, impact ratings, and assessment elements not supported by the source documents.


SCOPE is designed to broaden the scenarios, impacts, and stakeholders available for human review, rather than to produce final ethical judgments. Its intermediate outputs---including extracted workflows, entities, events, simulated changes, and finalized scenarios---remain inspectable, enabling assessors to examine how reported impacts were derived and to revise them where necessary. In this way, SCOPE helps organizations identify and organize potential impacts more systematically while leaving context-sensitive judgments to human assessors. 


We evaluate SCOPE across four AI systems in Child Welfare, Industrial Safety, Business Support, and Generative AI. Across all four systems, coverage and ablation analyses show that SCOPE identifies a broader range of non-redundant impacts and affected stakeholders than two baselines without SCOPE. In the SCOPE-NoSim ablation, SCOPE identifies more diverse stakeholder groups, suggesting that scenario simulation extends stakeholder analysis beyond the parties directly recoverable from the shared workflows, entities, and events.


We conduct a separate human evaluation with 28 evaluators trained in AI ethics and impact assessment on two South Korean public-sector AI systems in Child Welfare and Industrial Safety. Evaluators assess the plausibility of generated scenarios, the quality of impact analysis, and the assigned impact ratings. In pairwise comparisons with Direct Report, a baseline that generates impact reports directly from source documents, evaluators preferred SCOPE in 86\% of Thoroughness judgments and 82\% of Practical Usefulness judgments. At the same time, low inter-rater agreement on impact ratings demonstrates the variation inherent in judgments concerning the scale, likelihood, duration, and resolvability of ethical and social impacts. These findings support the use of SCOPE as an assistive framework for human-led AIIA rather than as a substitute for human judgment.

The main contributions of this paper are summarized as follows:
\begin{itemize}
    \setlength{\itemsep}{0pt}
    \setlength{\parskip}{0pt}
    \item We propose SCOPE, an LLM-assisted framework for scenario-based AIIA that extracts workflows and entities from source document, generates taxonomy-guided events, and simulates validated scenarios. It maps these scenarios to ethical criteria to produce impact reports.
    \item We evaluate SCOPE across four AI systems and show that it achieves broader non-redundant impact and stakeholder coverage than Direct Report and Direct Scenario Generation in both pooled and single-run analyses.
    \item The SCOPE-NoSim ablation isolates the effect of scenario simulation, showing that it increases stakeholder-group coverage within individual runs and reveals additional affected groups across domains.
    \item Human evaluation on two South Korean public-sector AI systems shows that trained evaluators selected SCOPE over Direct Report for Thoroughness and Practical Usefulness, while low inter-rater agreement on impact ratings points to the continued importance of human deliberation in AIIA.
\end{itemize}

\section{Related Work}
\subsection{AI Impact Assessment and Scenario-Based Governance}

AIIA is a process for evaluating how AI systems may affect individuals, organizations, and society. It is increasingly formalized in regulatory and policy frameworks~\cite{stahl2023systematic}. The EU AI Act and South Korea’s AI Basic Act provide legal bases for impact assessment of high-risk or high-impact AI systems, while frameworks such as Canada’s Directive on Automated Decision-Making, UNESCO’s Recommendation on the Ethics of AI, the OECD AI Principles, and the U.S. NIST AI Risk Management Framework (RMF) emphasize the need to assess AI risks and impacts throughout the AI lifecycle~\cite{eu_ai_act_article27, actonai2026, 925786, oecd2019aiprinciples, canada_adm2019, unesco2022ethicsai}.

A central challenge in AIIA is applying abstract ethical and legal principles to the specific AI system under assessment and its deployment context. Organizations must identify affected stakeholders, anticipate intended and unintended impacts, and evaluate those impacts under concrete operational conditions. This makes AIIA difficult to conduct as a purely checklist-based exercise. Scenario-based assessment is especially important because AI impacts often depend on how system behavior unfolds within deployment contexts, stakeholder relationships, and organizational procedures~\cite{altai2020,fria_2025,kisdi_2026_ai_impact}.

Existing tools support documentation and compliance~\cite{rintamaki2024automatedaiactfria, altai2020, canada_adm2019}, but provide limited assistance in constructing operational scenarios or examining how impacts emerge through interactions among system components and affected stakeholders. Recent studies have explored using LLMs to generate examples of potential harms and draft impact assessment reports \cite{buinca2023ahafacilitatingaiimpact, allaham2024evaluatingcapabilitiesllmssupporting, 10662938}. However, these approaches often require practitioner-provided assessment context, focus on specific domains, or do not directly connect generated outputs to formal AIIA criteria and supporting evidence. SCOPE addresses this gap by making scenario construction part of the assessment workflow: it derives a system-specific assessment setting from source materials and uses the resulting scenarios for criteria-based impact analysis.

\subsection{LLM-based Risk Identification and Social Simulation}

LLMs have been used to identify potential risks through red-teaming, harm generation, and safety evaluation. Red-teaming approaches generate adversarial interactions to uncover failure modes, vulnerabilities, and misuse cases~\cite{perez2022redteaminglanguagemodels,weidinger2024starsociotechnicalapproachred}. While these methods are valuable for detecting unsafe system behavior, AIIA requires a broader analysis of how technical behavior interacts with ordinary use, institutional procedures, and stakeholder decisions to produce positive and negative consequences across the system lifecycle~\cite{weidinger2023sociotechnicalsafetyevaluationgenerative}. 

LLM-based social simulation provides another relevant foundation. Generative agents and multi-agent systems can model interactions among actors and reveal dynamics that are difficult to capture through static analysis alone~\cite{park2023generativeagentsinteractivesimulacra,gao2025s3socialnetworksimulationlarge,li2023camelcommunicativeagentsmind, richards2026networked}. Prior work, however, often starts from predefined agents, simulation settings, and interaction protocols. SCOPE takes a system-specific approach by deriving the relevant actors and operational setting from the system under assessment and linking simulated interactions to criteria-based impact reports.

\section{The SCOPE Framework}

\subsection{Overview}

SCOPE's design follows three principles. First, \textbf{groundedness}: intermediate outputs are linked to source documents or earlier pipeline outputs, making final reports traceable to supporting evidence. Second, \textbf{domain independence}: SCOPE avoids domain-specific scenario templates or stakeholder lists, deriving them instead from documents and taxonomies. Third, \textbf{inspectability}: intermediate structures are exposed as named objects, supporting human review and revision. This design makes SCOPE a staged assessment pipeline, not a direct document-to-report generator.

Figure \ref{fig:framework} outlines the SCOPE pipeline. The input is a set of source materials for the AI system under assessment, such as a development record, deployment specification, or operational guideline. These materials need not be prepared specifically for impact assessment. SCOPE proceeds in four stages: extracting workflows, agents, objects; generating taxonomy-grounded events; simulating how these events unfold through interactions among agents, objects, and affected parties; and mapping outcomes to ethical criteria to produce a structured impact report. 	See “Pipeline Implementation” in the extended version for implementation details.

\subsection{Workflow and Entity Extraction}

The first stage constructs a document-based representation of the AI system. We extract the system’s operational workflow across five lifecycle stages: data collection and preprocessing, model development and training, result generation or prediction, deployment and real-world operation, and management and monitoring. The extracted workflow is refined through self-refinement to correct omissions or inconsistencies with the source document~\cite{madaan2023selfrefineiterativerefinementselffeedback} .

For each workflow stage, we extract Agents, individuals or organizations that perform tasks or may be affected by the system, and Objects, data, models, documents, or other artifacts used, generated, or transformed during the workflow. We additionally infer Affected Parties, individuals or organizations that may be affected by the system even when the source document does not name them.

\subsection{Event Generation}

The second stage generates operational events as simulation inputs. Because AI systems vary across domains, SCOPE does not rely on predefined domain-specific scenarios. Instead, it generates events from two complementary event sources: object-level deviations and actor-level failure modes.

Object-level deviations apply HAZOP guide words to workflow objects such as data, models, and documents, capturing conditions such as missing, delayed, incorrect, or excessive information~\cite{iec61882_2016}. Actor-level failure modes use Reason’s Human Error taxonomy to capture mistakes, slips, misjudgments, and rule violations by human or organizational actors~\cite{Rasmussen1983, Reason1990}. To capture scenarios in which the AI system operates as intended, we additionally include a normal property. Together, these event types provide a systematic basis for simulating normal operation and deviations in workflow objects or actor behavior across different AI systems.
These event types cover complementary object-level and actor-level conditions across different AI systems. Figure \ref{fig:framework} shows the event properties. Events are filtered using embedding similarity to remove surface-level redundancies. Following prior work on LLM-based evaluation~\cite{zheng2023judging}, a separate LLM-based Validator assesses each event for workflow plausibility, role consistency, and alignment with the intended risk property.

\subsection{Scenario Simulation}

Using validated events as seeds, SCOPE performs iterative scenario simulation to examine how an event may propagate through agents, objects, and affected parties in an operational context. As shown in Figure~\ref{fig:framework}, each event initiates a scenario branch that is expanded one change at a time.

At each iteration, SCOPE selects one to three entities from the agents, objects, or affected parties, each generating a change and scenario branch.  A change is represented as an \textit{Action}, \textit{State}, or \textit{Effect}, depending on the entity's role. The selected entity and its change are appended to the scenario history, which provides the context for the next iteration.

The Validator checks whether each proposed change is feasible within the workflow, follows causally from the preceding step, and avoids repetition within the branch and duplication across branches. It assesses expandability by checking whether the scenario has reached a natural endpoint. Expansion stops when a change fails validation or the scenario reaches such an endpoint. The Validator determines whether each branch should continue or terminate. The finalized scenarios are then used as evidence for the subsequent ethics impact assessment. See “Scenario Branch Validation” in the extended version for the validation prompt and branch termination rules.

\subsection{Ethics Impact Assessment}

The final stage converts simulated scenarios into a structured impact report. An impact refers to a concrete ethical or social consequence that may arise from the AI system’s development, deployment, or use. Each generated impact item consists of a keyword and a description explaining ethical and social implications.

SCOPE evaluates impacts against ten ethical criteria drawn from the Korean National AI Ethics Standards~\cite{kisdi_2026_ai_impact}, supplemented with checklist items from the U.S. NIST RMF, EU's ALTAI and FRIA to ensure broader applicability~\cite{altai2020, fria_2025, 925786}. Several of these criteria, including privacy and transparency, recur in international AI ethics guidelines, with variation in how they are interpreted and implemented \cite{jobin2019global}. For each criterion, SCOPE drafts positive and negative impacts from the generated scenarios, critiques them for omissions and unsupported claims, revises them, and standardizes tone and format.

Each impact is linked to direct, indirect, and unintended stakeholders and rated along dimensions informed by prior impact-assessment practice, including scale, duration, likelihood, and resolvability ~\cite{fria_2025,kisdi_2026_ai_impact}. SCOPE also marks Not Found items when required assessment elements lack sufficient support in the source materials, making the limits of document-based assessment explicit.

\section{Evaluation}

We evaluate SCOPE through three analyses. Human evaluation assesses SCOPE-generated outputs and compares them with Direct Report. Impact coverage analysis compares SCOPE with Direct Report and Direct Scenario Generation to measure non-redundant impact coverage. Finally, a SCOPE-NoSim ablation isolates the contribution of the scenario simulation stage.

\subsection{Human Evaluation}

Human evaluation is necessary because scenario plausibility and the quality of impact analysis require contextual judgment beyond automatic metrics. We assess SCOPE in two ways: absolute ratings of SCOPE-generated outputs and pairwise comparison against Direct Report. Because SCOPE derives impact reports from simulated scenarios, we assess both the plausibility of those scenarios and the quality of the impacts and stakeholder identifications they support. We use Thoroughness and Practical Usefulness in the pairwise comparison to assess how well the reports broaden the range of impacts considered and support human review.

\paragraph{Evaluation Setup.}
To match the language background of the evaluators we recruited, we focused on two high-stakes AI systems in South Korea’s public sector with documentation covering their development, deployment, and operation. Both systems are documented across development, deployment, and operational processes. The Industrial Safety system classifies accident reports by construction type and work process and identifies relevant legal violations~\cite{ryu2024development-en}, while the E-Child Happiness Support System identifies children at risk of abuse or neglect and notifies local governments so that welfare officers can conduct home visits and connect families to public services~\cite{e-child}.

The evaluation involved 28 trained evaluators who completed a semester-long graduate course in AI ethics in 2024 or 2025. During the course, they studied the ethical principles used in our assessment and conducted AI impact assessment projects under the supervision of an instructor with expertise in law and ethics. Evaluators were randomly assigned to one of two target systems: Child Welfare (N=14) or Industrial Safety (N=14). 

For their assigned domain, evaluators were provided with a detailed system summary derived from the source document, definitions of the ethical criteria, and anonymized outputs. Evaluators were not informed which output was generated by SCOPE. Each evaluator rated 10 scenarios sampled from the SCOPE report and 10 negative impact items, one per ethical criterion. For pairwise comparison, evaluators compared two anonymized impact reports for the same system: a SCOPE-generated report and a Direct Report baseline output.

See “Human Evaluation Details” in the extended version for recruitment, evaluation procedures, and survey questions.

\begin{figure}[t]
    \centering
    \includegraphics[width=\columnwidth]{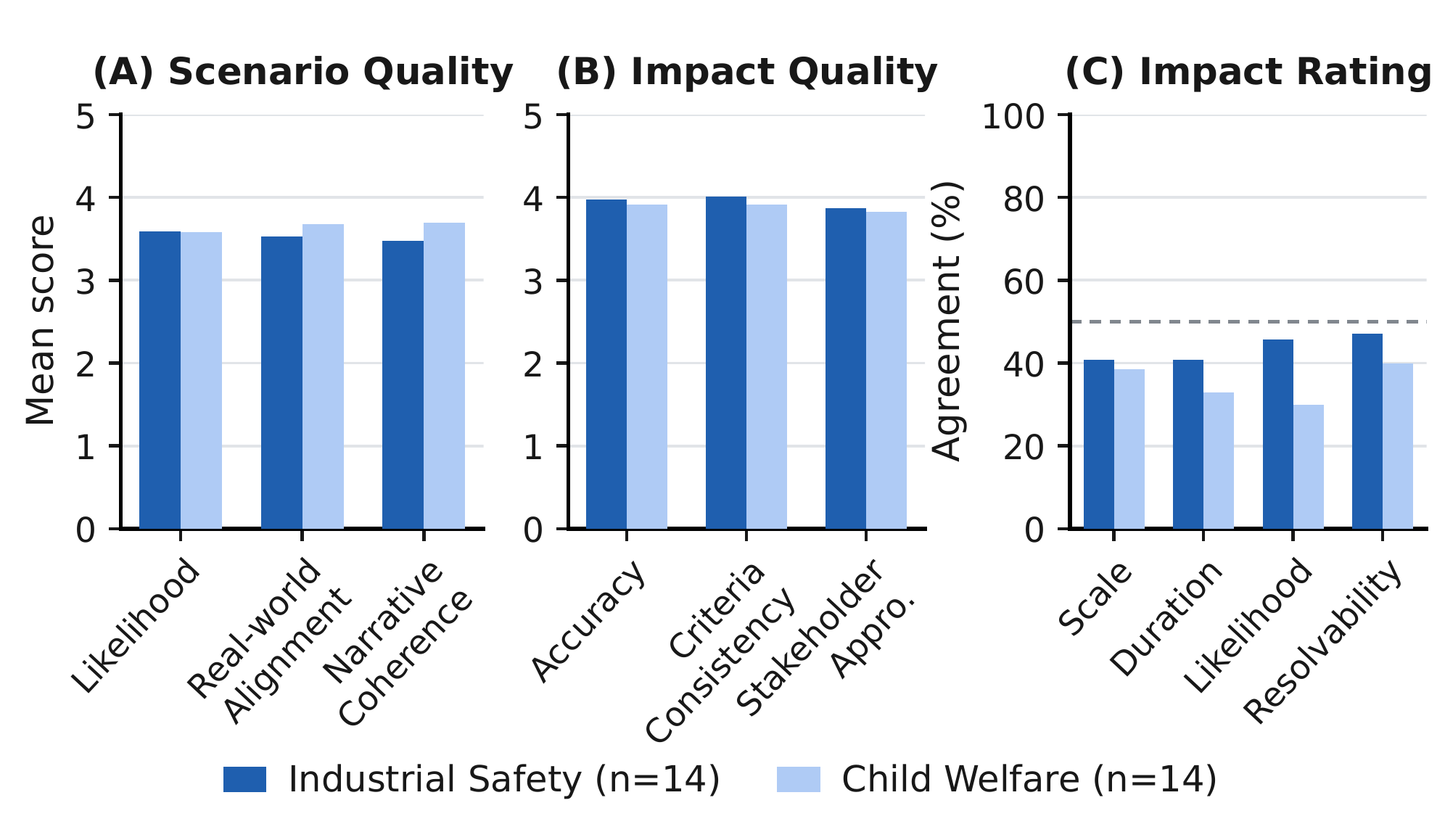}
    \caption{Human evaluation results across Industrial Safety and
    Child Welfare domains. (A)~Scenario quality by dimension.
    (B)~Impact analysis quality by dimension.
    (C)~Agreement between SCOPE and human ratings.}
    \label{fig:human_eval}
\end{figure}

\paragraph{Scenario Quality.}

We evaluate generated scenarios using three 5-point criteria: Likelihood, Real-world Alignment, and Narrative Coherence. Likelihood measures operational plausibility, Real-world Alignment measures consistency with deployment context and stakeholder roles, and Narrative Coherence measures logical consistency and completeness of causal flow. Scores are moderately high across all criteria, averaging around 3.6 out of 5, with no significant difference between Child Welfare and Industrial Safety (Mann-Whitney $U$, $p > 0.05$). This suggests that SCOPE generates comparably plausible and coherent scenarios across the two systems (Figure~\ref{fig:human_eval}A).

\paragraph{Impact Analysis Quality.}

We evaluate impact analysis under the ten ethical criteria using three dimensions: Accuracy, Criteria Consistency, and Stakeholder Appropriateness. Accuracy measures whether relevant ethical issues are captured. Criteria Consistency measures alignment with the given ethical criteria. Stakeholder Appropriateness measures whether direct, indirect, and unintended stakeholders are appropriately included.

Mean scores across the three dimensions are 3.94, 3.96, and 3.85, respectively. We again find no significant difference between domains (Mann-Whitney $U$, $p > 0.05$), indicating that impact analysis quality remains stable across the two systems (Figure~\ref{fig:human_eval}B).

\paragraph{Agreement on Impact Ratings.}

We examine agreement between SCOPE-assigned and human ratings across four dimensions: Scale, Duration, Likelihood, and Resolvability. Agreement rates range from 41\% to 47\% for Industrial Safety and from 30\% to 40\% for Child Welfare. Consistent with these modest agreement rates, human evaluators also showed low agreement with one another across both domains (ordinal Krippendorff's $\alpha \leq 0.19$), frequently assigning different ratings to the same impacts.

These results suggest that AIIA ratings are value-sensitive rather than purely objective. Evaluators may differ in background, risk tolerance, and interpretation of affected stakeholders. This supports our framing of SCOPE as an assistive system that structures candidate impacts and ratings for human review, rather than replacing human judgment.

\paragraph{Pairwise Comparison with Direct Report.}

We compare SCOPE with \textbf{Direct Report}, a baseline that prompts the LLM to generate an impact report directly from the source document without intermediate scenario generation. Trained evaluators choose between SCOPE and Direct Report outputs on two criteria: Thoroughness and Practical Usefulness. Thoroughness measures broader coverage of relevant impacts, while Practical Usefulness measures suitability for practical impact assessment. 

\begin{figure}[t]
    \centering
    \includegraphics[width=\columnwidth]{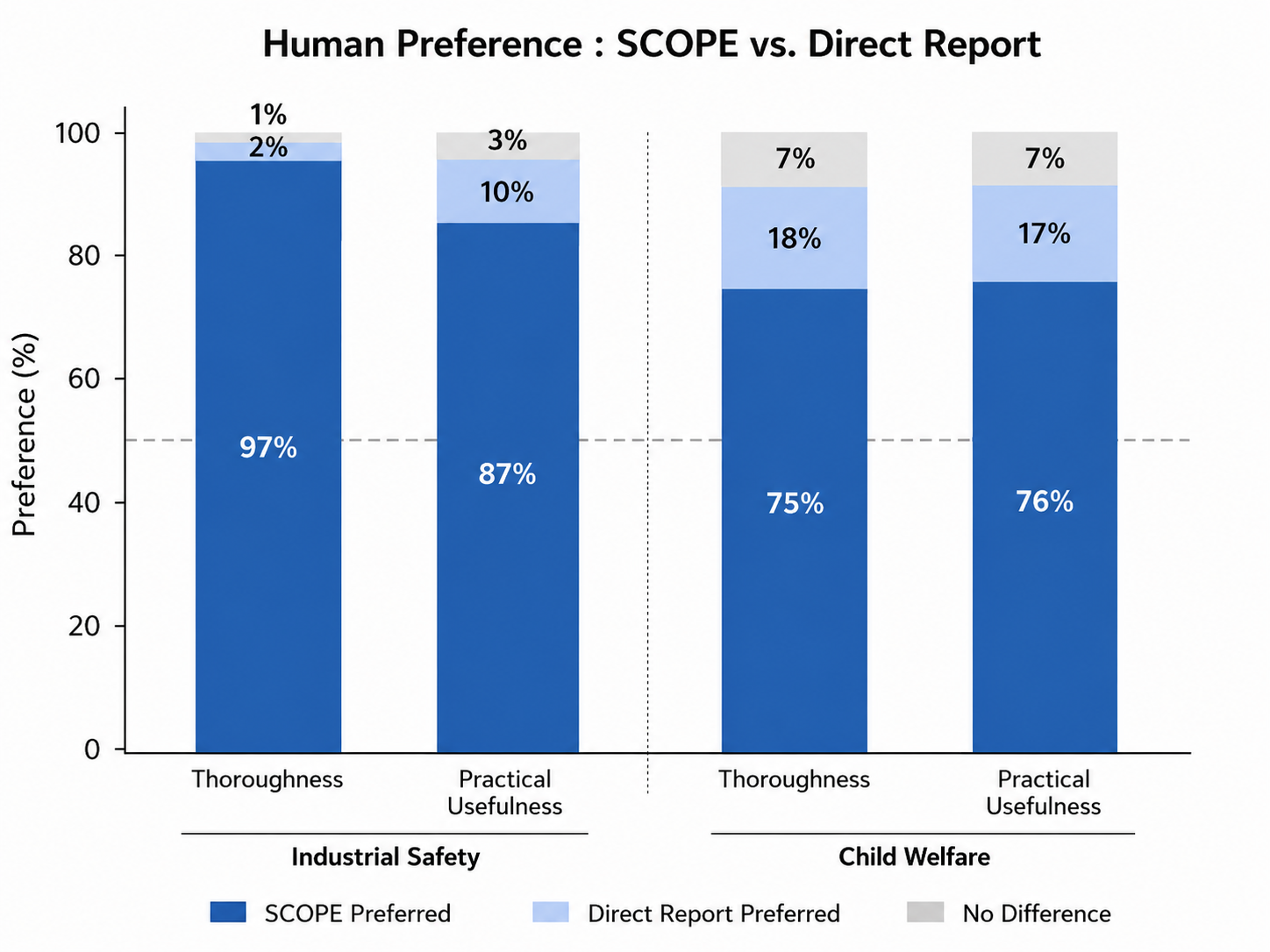}
    \caption{Evaluator preferences in pairwise comparisons between SCOPE and Direct Report.}
    \label{fig:human_preference}
\end{figure}

SCOPE was preferred over Direct Report in 86\% of Thoroughness comparisons and 82\% of Practical Usefulness comparisons. Preferences are consistent across both domains, with 97\% Thoroughness preference and 87\% Practical Usefulness preference in Industrial Safety, and 75\% Thoroughness preference and 76\% Practical Usefulness preference in Child Welfare. SCOPE is preferred across all ten ethical criteria (Binomial test, $p < 0.05$) (Figure~\ref{fig:human_preference}).

\paragraph{Qualitative Feedback.}

Evaluators also indicated their overall view of SCOPE. 96.4\% acknowledged the viability of automation in impact assessment: 64.3\% considered it adoptable within a limited scope, while 32.1\% viewed it as necessary but requiring human oversight. 

Free-form responses similarly described SCOPE as useful for expanding the range of impacts and stakeholders considered, while emphasizing expert review due to concerns about overreliance, factual verification, and context-sensitive ethical judgment. This feedback reinforces SCOPE’s role as an assistive tool for structuring impact exploration.
\begin{table}[t]
\centering
\small
\setlength{\tabcolsep}{1.4pt}
\renewcommand{\arraystretch}{1.02}

\begin{tabular}{@{}llccc@{}}
\toprule
\textbf{Domain}
& \textbf{Condition}
& \shortstack{\textbf{Cumulative}\\\textbf{Impact}}
& \shortstack{\textbf{Mean/run}\\\textbf{Impact}}
& \shortstack{\textbf{Mean/run}\\\textbf{Stakeholder}} \\
\midrule

\shortstack[l]{Child\\Welfare}
& SCOPE
& \textbf{90.0}
& \textbf{80.7} (5.8)
& \textbf{74.2} (8.3) \\
& Direct Scenario
& 76.7
& 64.3 (3.9)
& 59.2 (14.9) \\
& Direct Report
& 70.3
& 66.3 (2.5)
& 59.2 (8.3) \\
\addlinespace[1.5pt]

\shortstack[l]{Industrial\\Safety}
& SCOPE
& \textbf{88.9}
& \textbf{80.0} (6.3)
& 85.0 (11.3) \\
& Direct Scenario
& 63.9
& 60.6 (2.6)
& \textbf{87.0} (10.6) \\
& Direct Report
& 66.7
& 62.8 (2.3)
& 84.0 (5.2) \\
\addlinespace[1.5pt]

\shortstack[l]{Business\\Support}
& SCOPE
& \textbf{82.2}
& \textbf{72.7} (7.1)
& \textbf{83.0} (8.2) \\
& Direct Scenario
& 68.9
& 56.0 (3.6)
& 80.0 (14.1) \\
& Direct Report
& 53.3
& 50.0 (3.7)
& 79.0 (16.0) \\
\addlinespace[1.5pt]

\shortstack[l]{Generative\\AI}
& SCOPE
& \textbf{88.1}
& \textbf{76.0} (7.6)
& \textbf{70.0} (9.1) \\
& Direct Scenario
& 54.8
& 37.6 (2.9)
& 68.9 (8.4) \\
& Direct Report
& 61.9
& 55.0 (4.0)
& 57.2 (7.9) \\

\bottomrule
\end{tabular}

\caption{Impact type and stakeholder coverage across 10  runs (\%).
Mean/run values are reported as mean (sample SD).}
\label{tab:coverage}
\end{table}

\subsection{Impact and Stakeholder Coverage Analysis}

We examine whether SCOPE broadens the coverage of non-redundant impacts and affected stakeholders across four AI systems in Child Welfare, Industrial Safety, Business Support, and Generative AI\cite{singh2026openaigpt5card, govuk_dbt_ai_summariser_2025}. We compare three generation conditions: SCOPE, Direct Report, and Direct Scenario Generation.


\textbf{Direct Report} generates impact items directly from the system document. \textbf{Direct Scenario Generation} prompts the LLM to generate scenarios directly from the system document and then derives impact items from those scenarios. Each condition is run independently ten times using the same source materials, ethical criteria, and base LLM. See “Baselines and Ablation” and “Stronger Direct-Generation Models” in the extended version for baseline prompts and additional model comparisons.

To compare the breadth of the generated outputs, we consolidate semantically equivalent impacts and stakeholders across conditions and runs using LLM-based semantic grouping. We then manually review every group and its members. Groups that combine substantively different mechanisms or consequences are split, semantically duplicate or overly narrow groups are merged, misclassified items are reassigned, and malformed or invalid items are excluded. See “Semantic Grouping” and “Manual Review” in the extended version for the grouping and review procedures.

For each domain and comparison, we measure coverage against the set of manually reviewed impact or stakeholder groups pooled across all conditions and runs. \textit{Cumulative Impact Type Coverage} is the share of impact groups identified at least once across a condition's ten runs. \textit{Mean Single-Run Impact Type Coverage} is the average share identified per run. For stakeholders, the baseline comparison reports only \textit{Mean Single-Run Stakeholder Coverage}, calculated in the same way, because cumulative stakeholder coverage approaches saturation. We interpret these coverage results alongside the human evaluation findings and qualitative examples to better assess the practical value of the additional impacts and stakeholders identified by SCOPE.

\paragraph{Impact Coverage Results.}

SCOPE achieves the highest \textit{Cumulative Impact Type Coverage} and \textit{Mean Single-Run Impact Type Coverage} across all four systems (Table~\ref{tab:coverage}). Its cumulative coverage exceeds that of the strongest baseline by 12.8--26.7 percentage points, with the largest differences observed in Industrial Safety and Generative AI. This indicates that, when outputs are aggregated across repeated runs, SCOPE identifies a broader range of distinct impact types than either direct-generation baseline.

The same pattern holds at the individual-run level. SCOPE exceeds the strongest baseline in \textit{Mean Single-Run Impact Type Coverage} by 14.2--20.9 percentage points across the four domains. The per-run results indicate that SCOPE’s broader pooled coverage is not explained only by aggregation across repeated runs. On average, a single SCOPE run also captures a larger share of the observed impact types than the direct-generation baselines.


A qualitative review of impact types identified only by SCOPE shows that these additional groups represent substantively distinct ethical consequences rather than minor variations in wording. In Child Welfare, for example, the source document describes notifications to local governments and follow-up home visits. A scenario generated by SCOPE illustrates how a false positive could lead to direct intervention by law enforcement. SCOPE also identifies risks from operational overload, which could weaken case verification and allow erroneous risk assessments to persist, and from misleading performance metrics, which could distort subsequent policy decisions. These examples show how SCOPE’s broader coverage captures potential harms that emerge through operational and institutional processes.


\paragraph{Stakeholder Coverage Results.} 
SCOPE achieves the highest \textit{Mean Single-Run Stakeholder Coverage} in three of the four domains (Table~\ref{tab:coverage}). The largest advantage appears in Child Welfare, where SCOPE exceeds both baselines by 15.0 percentage points. In Industrial Safety, Direct Scenario Generation achieves 87.0\%, comparable to SCOPE's 85.0\% given the run-to-run variation in both conditions. Overall, SCOPE identifies a broader set of affected parties within a single assessment run in most domains and remains comparable to the strongest baseline in Industrial Safety. 

Direct Scenario Generation achieved stakeholder coverage comparable to SCOPE in three of the four domains (excluding Child Welfare). This pattern suggests that scenario-based reasoning itself may play an important role in identifying affected stakeholders. We therefore examine in the next section whether SCOPE's scenario simulation stage provides additional stakeholder coverage beyond the shared workflows, entities, and events through the SCOPE-NoSim ablation.


\subsection{Ablation: Effect of Scenario Simulation}

To isolate the contribution of scenario simulation, we pair each SCOPE run with a SCOPE-NoSim run. Both runs use the same base LLM, source documents, and ethical criteria. SCOPE-NoSim reuses the extracted workflows, entities, and validated events from its paired SCOPE run and proceeds directly to impact generation using those events and the source evidence.

Because both conditions begin with the same extracted entities and validated events, we focus on stakeholder coverage to examine whether simulation adds affected parties that are not identified from the shared inputs.

We semantically group equivalent stakeholders identified across the two conditions and ten runs, and manually review every resulting group and its members using the same procedure as in the coverage analysis. We report two complementary measures. \textit{Cumulative Stakeholder Coverage}  measures the stakeholder groups identified after aggregating all ten runs, and \textit{Mean Single-Run Stakeholder Coverage} reports the breadth achieved in an individual run, averaged across the ten runs.

\begin{table}[t]
\centering
\small
\setlength{\tabcolsep}{1.2mm}
\renewcommand{\arraystretch}{1.08}

\begin{tabular}{@{}lcccc@{}}
\toprule
\textbf{Domain}
& \multicolumn{2}{c}{\textbf{Cumulative}}
& \multicolumn{2}{c}{\textbf{Mean/run}} \\
\cmidrule(lr){2-3}
\cmidrule(lr){4-5}

& \textbf{SCOPE}
& \textbf{NoSim}
& \textbf{SCOPE}
& \textbf{NoSim} \\
\midrule

Child Welfare
& \textbf{100.0}
& 85.7
& \textbf{90.0} (5.0)
& 73.6 (3.5) \\

\addlinespace[1.5pt]

Industrial Safety
& \textbf{92.9}
& 78.6
& \textbf{85.0} (12.5)
& 61.4 (11.8) \\

\addlinespace[1.5pt]

Business Support
& \textbf{100.0}
& \textbf{100.0}
& \textbf{88.9} (9.2)
& 78.5 (7.2) \\

\addlinespace[1.5pt]

Generative AI
& \textbf{94.7}
& 84.2
& \textbf{81.1} (10.3)
& 58.4 (6.3) \\

\bottomrule
\end{tabular}

\caption{Stakeholder coverage in the SCOPE-NoSim ablation across 10 runs
(\%). Mean/run values are reported as mean (sample SD).}
\label{tab:stakeholder_ablation}
\end{table}
\paragraph{Ablation Results.}

SCOPE achieves higher \textit{Mean Single-Run Stakeholder Coverage} than SCOPE-NoSim in all four domains (Table~\ref{tab:stakeholder_ablation}), with differences ranging from 10.4 to 23.6 percentage points. The largest gains appear in Industrial Safety and Generative AI. SCOPE also achieves higher \textit{Cumulative Stakeholder Coverage} in Child Welfare, Industrial Safety, and Generative AI. In Business Support, both conditions recover the same cumulative stakeholder set across 10 runs, but SCOPE retains a 10.4-point advantage in mean single-run coverage. Thus, even when repeated NoSim runs eventually recover the same overall set, simulation enables more of those stakeholders to be identified within an individual assessment. 

The gap in cumulative coverage further shows that simulation identifies stakeholder groups that were not recovered by SCOPE-NoSim in any of the ten evaluated runs. These include external oversight bodies in Child Welfare, workers' compensation institutions in Industrial Safety, and AI-safety researchers, local communities, and third-party service providers in Generative AI. These groups do not simply enlarge the stakeholder list. They represent parties whose relevance becomes visible when operational events are expanded through stakeholder interactions. In Industrial Safety, the source document notes that AI-generated legal provisions may contain errors. In one simulated scenario, an attorney submitted an incorrect provision as evidence, and the court rejected it. Impact generation then identified potential delays in workers’ compensation and judicial remedies for injured workers and surviving family members. The paired SCOPE-NoSim run did not identify these stakeholder groups. Overall, the ablation indicates that scenario simulation improves within-run stakeholder coverage and, in several domains, identifies indirectly affected parties beyond those captured from the shared workflows, entities, and events alone.
\section{Conclusion}

To operationalize scenario-based AIIA, we proposed SCOPE, an LLM-assisted framework that derives workflows and entities from source materials, generates object- and actor-level events grounded in HAZOP and human-error taxonomies, and applies ethical criteria to simulated scenarios to identify the AI system’s ethical and social impacts and compile impact assessment reports. Across four AI systems, SCOPE identifies a broader range of distinct impact types than Direct Report and Direct Scenario Generation, both across repeated runs and within individual assessments, while also identifying a broader set of affected stakeholders in most systems. The SCOPE-NoSim ablation further shows that scenario simulation improves stakeholder discovery beyond shared workflows, entities, and events alone. 

Evaluators preferred SCOPE over Direct Report on Thoroughness and Practical Usefulness. At the same time, low inter-rater agreement on impact ratings underscores that AIIA remains contextual and value-sensitive. SCOPE should therefore be used as an assistive tool that supports core AIIA tasks by producing inspectable scenarios, assessing potential impacts against ethical criteria, identifying affected stakeholders, compiling supporting evidence, and flagging Not Found items. By making these tasks more systematic and practicable, SCOPE can support AI developers and public agencies navigating emerging AIIA requirements, while reaffirming the essential role of human judgment in final ethical assessment.

\section{Limitations}

One important limitation concerns the validation of prospective ethical impact claims. AIIA lacks exhaustive ground truth, leaving open whether even plausible, scenario-supported impacts will occur, how severe they will be, and how they should be weighed in practice. Source document quality affects which impacts SCOPE can identify. In our Child Welfare experiment, SCOPE identified key impacts from reduced versions of the source document (see “Sensitivity to Source Documentation” in the extended version). 
Coverage measures relative breadth within the pool of impact and stakeholder groups identified across the evaluated methods, so impacts and stakeholders missed by every method fall outside the comparison. The human evaluation compared SCOPE only with Direct Report on two South Korean public-sector systems, and its findings reflect the perceived quality and usefulness of the outputs among evaluators trained in AI ethics and impact assessment. Future work should test impact claims through domain expert review, stakeholder feedback, and follow-up studies in real world AIIA settings. It should also involve domain practitioners across more deployment contexts and compare SCOPE with Direct Scenario Generation and SCOPE-NoSim.

\section*{Ethical Statement}

This study involves human participants who evaluated AI-generated impact assessment reports. The evaluation protocol was approved by an Institutional Review Board (IRB). Evaluators provided informed consent through an online procedure, received appropriate compensation, and response data were anonymized.


SCOPE is designed to support human-led impact assessment, not replace professional judgment. Before using SCOPE outputs in official assessments, practitioners should review them and revise them as needed to avoid introducing inaccurate or unsupported claims into final assessment documents. To reduce this risk, SCOPE labels assessment elements lacking sufficient source support as Not Found and provides supporting scenarios for each identified impact so that practitioners can inspect and verify the output.


\section{Acknowledgments}
This work was supported by the National Research Foundation of Korea (NRF) grant funded by the Korean government (MSIT) in 2026. (Grant No. RS-2023-00222663, Title:  Center for Optimizing Hyperscale AI Models and Platforms). This work was supported by the Ministry of Education of the Republic of Korea and the National Research Foundation of Korea(NRF-2023S1A5A8076585). This work was supported by the BrainPool Program through the National Research Foundation of Korea (NRF) funded by the Ministry of Science and ICT (grant number: 2022H1D3A2A01082266, Research Title: Assessing Trustworthy AI).

{\bibliography{aaai2027}}

@article{jobin2019global,
  author  = {Jobin, Anna and Ienca, Marcello and Vayena, Effy},
  title   = {The global landscape of {AI} ethics guidelines},
  journal = {Nature Machine Intelligence},
  year    = {2019},
  volume  = {1},
  number  = {9},
  pages   = {389--399},
  doi     = {10.1038/s42256-019-0088-2}
}

@misc{eu_ai_act_article27,
  author       = {{European Union}},
  title        = {Regulation ({EU}) 2024/1689 Laying Down Harmonised
                  Rules on Artificial Intelligence
                  ({Artificial Intelligence Act})},
  year         = {2024},
  howpublished = {Official Journal of the European Union,
                  L 2024/1689, 12 July 2024},
  note         = {CELEX: 32024R1689. Available at
                  \url{https://eur-lex.europa.eu/eli/reg/2024/1689/oj}.
                  Accessed: 2026-07-29}
}

@misc{actonai2026,
  author       = {{AI Basic Act}},
  title        = {Framework Act on the Development of Artificial Intelligence and the Creation of a Foundation for Trust},
  howpublished = {Act No. 21311},
  year         = {2026},
  note         = {Available at \url{https://www.law.go.kr}},
  key          = {Korea}
}

@techreport{startupall2025ai,
  author      = {{Startup Alliance}},
  title       = {{AI} Act and Startups: The Reality Faced by {AI} Startups},
  institution = {Startup Alliance},
  year        = {2025},
  month       = {December},
  type        = {Startup Ecosystem Trend Report},
  address     = {Seoul, South Korea},
  url         = {https://startupall.kr/resource/data/ai-%EA%B8%B0%EB%B3%B8%EB%B2%95%EA%B3%BC-%EC%8A%A4%ED%83%80%ED%8A%B8%EC%97%85-ai-%EC%8A%A4%ED%83%80%ED%8A%B8%EC%97%85%EC%9D%B4-%EA%B2%AA%EB%8A%94-%ED%98%84%EC%8B%A4}
}

@techreport{altai2020,
  author      = {{HLEG-AI}},
  title       = {Assessment List for Trustworthy Artificial Intelligence (ALTAI) for self-assessment},
  institution = {European Commission},
  year        = {2020},
  month       = {July},
  type        = {Report},
  number      = {KK-02-20-479-EN-N},
  doi         = {10.2759/002360},
  url         = {https://ec.europa.eu/digital-single-market/en/high-level-expert-group-artificial-intelligence}
}

@techreport{fria_2025,
  author      = {{Danish Institute for Human Rights}},
  title       = {A Guide to Fundamental Rights Impact Assessments (``FRIA'') Under the EU Artificial Intelligence Act},
  institution = {Danish Institute for Human Rights and European Center for Not-for-Profit Law},
  year        = {2025},
  month       = {December},
  url         = {https://ecnl.org/sites/default/files/2025-12/ECNL%20DIHR%20Guide%20to%20FRIA%20Dec%202025.pdf}
}

@techreport{kisdi_2026_ai_impact,
  author      = {{KISDI}},
  title       = {Guidelines for Artificial Intelligence Impact Assessment},
  institution = {Ministry of Science and ICT},
  year        = {2026},
  address     = {Sejong, South Korea},
  type        = {Research Report},
  note        = {In Korean}
}

@misc{rintamaki2024automatedaiactfria,
      title={Towards An Automated AI Act FRIA Tool That Can Reuse GDPR's DPIA}, 
      author={Tytti Rintamaki and Harshvardhan J. Pandit},
      year={2024},
      eprint={2501.14756},
      archivePrefix={arXiv},
      primaryClass={cs.CY},
      url={https://arxiv.org/abs/2501.14756}, 
}

@misc{perez2022redteaminglanguagemodels,
      title={Red Teaming Language Models with Language Models}, 
      author={Ethan Perez and Saffron Huang and Francis Song and Trevor Cai and Roman Ring and John Aslanides and Amelia Glaese and Nat McAleese and Geoffrey Irving},
      year={2022},
      eprint={2202.03286},
      archivePrefix={arXiv},
      primaryClass={cs.CL},
      url={https://arxiv.org/abs/2202.03286}, 
}

@inproceedings{weidinger2024starsociotechnicalapproachred,
    title = "{STAR}: {S}ocio{T}echnical Approach to Red Teaming Language Models",
    author = "Weidinger, Laura  and
      Mellor, John F J  and
      Pegueroles, Bernat Guill{\'e}n  and
      Marchal, Nahema  and
      Kumar, Ravin  and
      Lum, Kristian  and
      Akbulut, Canfer  and
      Diaz, Mark  and
      Bergman, A. Stevie  and
      Rodriguez, Mikel D.  and
      Rieser, Verena  and
      Isaac, William",
    editor = "Al-Onaizan, Yaser  and
      Bansal, Mohit  and
      Chen, Yun-Nung",
    booktitle = "Proceedings of the 2024 Conference on Empirical Methods in Natural Language Processing",
    month = nov,
    year = "2024",
    address = "Miami, Florida, USA",
    publisher = "Association for Computational Linguistics",
    url = "https://aclanthology.org/2024.emnlp-main.1200/",
    doi = "10.18653/v1/2024.emnlp-main.1200",
    pages = "21516--21532"
}

@misc{weidinger2023sociotechnicalsafetyevaluationgenerative,
      title={Sociotechnical Safety Evaluation of Generative AI Systems}, 
      author={Laura Weidinger and Maribeth Rauh and Nahema Marchal and Arianna Manzini and Lisa Anne Hendricks and Juan Mateos-Garcia and Stevie Bergman and Jackie Kay and Conor Griffin and Ben Bariach and Iason Gabriel and Verena Rieser and William Isaac},
      year={2023},
      eprint={2310.11986},
      archivePrefix={arXiv},
      primaryClass={cs.AI},
      url={https://arxiv.org/abs/2310.11986}, 
}

@misc{park2023generativeagentsinteractivesimulacra,
      title={Generative Agents: Interactive Simulacra of Human Behavior}, 
      author={Joon Sung Park and Joseph C. O'Brien and Carrie J. Cai and Meredith Ringel Morris and Percy Liang and Michael S. Bernstein},
      year={2023},
      eprint={2304.03442},
      archivePrefix={arXiv},
      primaryClass={cs.HC},
      url={https://arxiv.org/abs/2304.03442}, 
}

@misc{li2023camelcommunicativeagentsmind,
      title={CAMEL: Communicative Agents for "Mind" Exploration of Large Language Model Society}, 
      author={Guohao Li and Hasan Abed Al Kader Hammoud and Hani Itani and Dmitrii Khizbullin and Bernard Ghanem},
      year={2023},
      eprint={2303.17760},
      archivePrefix={arXiv},
      primaryClass={cs.AI},
      url={https://arxiv.org/abs/2303.17760}, 
}

@misc{gao2025s3socialnetworksimulationlarge,
      title={S$^3$: Social-network Simulation System with Large Language Model-Empowered Agents}, 
      author={Chen Gao and Xiaochong Lan and Zhihong Lu and Jinzhu Mao and Jinghua Piao and Huandong Wang and Depeng Jin and Yong Li},
      year={2025},
      eprint={2307.14984},
      archivePrefix={arXiv},
      primaryClass={cs.SI},
      url={https://arxiv.org/abs/2307.14984}, 
}

@misc{madaan2023selfrefineiterativerefinementselffeedback,
      title={Self-Refine: Iterative Refinement with Self-Feedback}, 
      author={Aman Madaan and Niket Tandon and Prakhar Gupta and Skyler Hallinan and Luyu Gao and Sarah Wiegreffe and Uri Alon and Nouha Dziri and Shrimai Prabhumoye and Yiming Yang and Shashank Gupta and Bodhisattwa Prasad Majumder and Katherine Hermann and Sean Welleck and Amir Yazdanbakhsh and Peter Clark},
      year={2023},
      eprint={2303.17651},
      archivePrefix={arXiv},
      primaryClass={cs.CL},
      url={https://arxiv.org/abs/2303.17651}, 
}

@techreport{iec61882_2016,
  author      = {{IEC}},
  title       = {Hazard and operability studies (HAZOP studies) -- Application guide},
  institution = {IEC},
  year        = {2016},
  number      = {IEC 61882:2016},
  address     = {Geneva, Switzerland},
  url         = {https://webstore.iec.ch/en/publication/24321}
}

@article{Rasmussen1983,
  title={Skills, Rules, and Knowledge; Signals, Signs, and Symbols, and Other Distinctions in Human Performance Models},
  author={Rasmussen, Jens},
  journal={IEEE Transactions on Systems, Man, and Cybernetics},
  volume={13},
  number={3},
  pages={257--266},
  year={1983}
}

@book{Reason1990,
  title={Human Error},
  author={Reason, James},
  year={1990},
  publisher={Cambridge University Press}
}

@techreport{e-child,
  title       = {A Foundation Study for the Mid-to-Long-Term Development of the e-Child Happiness Support System},
  author      = {Han, Eunhee and Park, Gyubeom and Choi, Bogeun and Ahn, Yujeong and Kim, Sol},
  institution = {Korea Social Security Information Service},
  year        = {2022},
  number      = {Research Report 22-02},
  address     = {Seoul, South Korea},
  note        = {In Korean}
}

@techreport{ryu2024development-en,
  author      = {Ryu, Kwan-Hee and Won, Jeong-Hoon and Kang, Seong-Yong},
  title       = {Development of a Construction Industrial Accident Statistical Classification and Analysis System Using Artificial Intelligence ({AI})},
  institution = {Chungbuk National University Industry-Academic Cooperation Foundation},
  year        = {2024},
  month       = {October},
  note        = {Funded by Occupational Safety and Health Research Institute (OSHRI), KOSHA},
  address     = {Cheongju, South Korea},
  language    = {Korean}
}

@misc{canada_adm2019,
  author       = {{Treasury Board of Canada Secretariat}},
  title        = {Directive on Automated Decision-Making},
  year         = {2019},
  note         = {Updated 2025},
  url          = {https://www.tbs-sct.canada.ca/pol/doc-eng.aspx?id=32592},
}

@techreport{unesco2022ethicsai,
  author      = {{UNESCO}},
  title       = {Recommendation on the Ethics of Artificial Intelligence},
  institution = {UNESCO},
  year        = {2022},
  type        = {Programme and meeting document},
  number      = {SHS/BIO/PI/2021/1},
  address     = {Paris, France},
  url         = {https://unesdoc.unesco.org/ark:/48223/pf0000381137},
  note        = {Adopted on 23 November 2021. 43 pages, illustrations.}
}

@misc{oecd2019aiprinciples,
  author       = {{OECD}},
  title        = {OECD AI Principles},
  year         = {2019},
  note         = {Updated 2024},
  url          = {https://oecd.ai/en/ai-principles},
}

@inproceedings{zheng2023judging,
  title={Judging {LLM}-as-a-Judge with {MT}-Bench and Chatbot Arena},
  author={Zheng, Lianmin and Chiang, Wei-Lin and Sheng, Ying and Zhuang, Siyuan and
          Wu, Zhanghao and Zhuang, Yonghao and Lin, Zi and Li, Zhuohan and Li, Dacheng and
          Xing, Eric P. and Zhang, Hao and Gonzalez, Joseph E. and Stoica, Ion},
  booktitle={Advances in Neural Information Processing Systems (NeurIPS)},
  volume={36},
  year={2023}
}

@misc{buinca2023ahafacilitatingaiimpact,
 title={AHA!: Facilitating AI Impact Assessment by Generating Examples of Harms}, 
      author={Zana Buçinca and Chau Minh Pham and Maurice Jakesch and Marco Tulio Ribeiro and Alexandra Olteanu and Saleema Amershi},
      year={2023},
      eprint={2306.03280},
      archivePrefix={arXiv},
      primaryClass={cs.HC},
      url={https://arxiv.org/abs/2306.03280}, 
}

@misc{allaham2024evaluatingcapabilitiesllmssupporting,
      title={Evaluating the Capabilities of LLMs for Supporting Anticipatory Impact Assessment}, 
      author={Mowafak Allaham and Nicholas Diakopoulos},
      year={2024},
      eprint={2401.18028},
      archivePrefix={arXiv},
      primaryClass={cs.CL},
      url={https://arxiv.org/abs/2401.18028}, 
}

@misc{geminiteam2025geminifamilyhighlycapable,
      title={Gemini: A Family of Highly Capable Multimodal Models}, 
     author = {{Gemini Team} and Anil, Rohan and
          Borgeaud, Sebastian and others},
      year={2025},
      eprint={2312.11805},
      archivePrefix={arXiv},
      primaryClass={cs.CL},
      url={https://arxiv.org/abs/2312.11805}, 
}

@ARTICLE{10662938,
  author={Bogucka, Edyta and Constantinides, Marios and Šćepanović, Sanja and Quercia, Daniele},
  journal={IEEE Internet Computing}, 
  title={AI Design: A Responsible Artificial Intelligence Framework for Prefilling Impact Assessment Reports}, 
  year={2024},
  volume={28},
  number={5},
  pages={37-45},
  doi={10.1109/MIC.2024.3451351}}

@misc{925786,
  author = {Elham Tabassi},
  title = {Artificial Intelligence Risk Management Framework (AI RMF 1.0)},
  year = {2023},
  month = {2023-01-26 05:01:00},
  publisher = {NIST Trustworthy and Responsible AI, National Institute of Standards and Technology, Gaithersburg, MD},
  url = {https://tsapps.nist.gov/publication/get_pdf.cfm?pub_id=936225},
  doi = {https://doi.org/10.6028/NIST.AI.100-1},
  language = {en},
}

@article{stahl2023systematic,
  title={A systematic review of artificial intelligence impact assessments},
  author={Stahl, Bernd Carsten and Antoniou, Josephina and Bhalla, Nitika and Brooks, Laurence and Jansen, Philip and Lindqvist, Blerta and Kirichenko, Alexey and Marchal, Samuel and Rodrigues, Rowena and Santiago, Nicole and Warso, Zuzanna and Wright, David},
  journal={Artificial Intelligence Review},
  volume={56},
  number={11},
  pages={12799--12831},
  year={2023},
  publisher={Springer},
  doi={10.1007/s10462-023-10420-8}
}

@misc{singh2026openaigpt5card,
      title={OpenAI GPT-5 System Card}, 
      author = {Singh, Aaditya and Fry, Adam and
          Perelman, Adam and others},
      year={2026},
      eprint={2601.03267},
      archivePrefix={arXiv},
      primaryClass={cs.CL},
      url={https://arxiv.org/abs/2601.03267}, 
}

@misc{govuk_dbt_ai_summariser_2025,
  author       = {{Department for Business and Trade}},
  title        = {DBT: Business Growth Service AI Summariser},
  year         = {2025},
  month        = oct,
  day          = {16},
  url          = {https://www.gov.uk/algorithmic-transparency-records/dbt-business-growth-service-ai-summariser},
  note         = {Algorithmic Transparency Record (ATRS v4.0), GOV.UK},
  urldate      = {2026-07-29}
}

@article{richards2026networked,
  title   = {Toward Simulating Networked Societies with Formal Institutions Using {AI} Agents},
  author  = {Richards, Michael and Cowser, Danny and Nielson, Daniel
             and Crandall, Jacob W.},
  journal = {Proceedings of the AAAI Conference on Artificial Intelligence},
  volume  = {40},
  number  = {46},
  pages   = {39143--39150},
  year    = {2026},
  doi     = {10.1609/aaai.v40i46.41262}
}



\clearpage
\appendix
\setcounter{secnumdepth}{2}
\raggedbottom

\DefineVerbatimEnvironment{PromptTemplate}{Verbatim}{
    breaklines=true,
    breakanywhere=true,
    breaksymbolleft={},
    breaksymbolright={},
    breakautoindent=true,
    fontsize=\scriptsize,
    frame=single,
    framesep=2mm
}
\setcounter{topnumber}{4}
\setcounter{bottomnumber}{2}
\setcounter{totalnumber}{6}
\setcounter{dbltopnumber}{2}
\renewcommand{\topfraction}{0.95}
\renewcommand{\bottomfraction}{0.85}
\renewcommand{\textfraction}{0.05}
\renewcommand{\floatpagefraction}{0.80}
\renewcommand{\dbltopfraction}{0.95}
\renewcommand{\dblfloatpagefraction}{0.80}
\makeatletter
\setlength{\@fptop}{0pt}
\setlength{\@fpbot}{0pt plus 1fil}
\setlength{\@dblfptop}{0pt}
\setlength{\@dblfpbot}{0pt plus 1fil}
\makeatother

\section{SCOPE Implementation and Model Configuration}
\label{app:scope_impl}

This appendix summarizes the implementation of SCOPE and the model
configuration used in the main experiments.
Section~\ref{app:pipeline_impl} describes the execution flow of the
pipeline, Section~\ref{app:models} reports the model tiers assigned to
each component, and Section~\ref{app:demo} presents the interactive web
demonstration.
The full prompt templates are provided separately in
Section~\ref{app:prompt_templates}.

\subsection{Pipeline Implementation}
\label{app:pipeline_impl}

SCOPE is implemented as a staged pipeline in which the output of each
component provides structured input to the next component.

First, the workflow and entity extraction stage processes the source
materials and constructs a document-grounded representation of the AI
system. It extracts operational workflows across five lifecycle stages
and identifies the associated Agents, Objects, and Affected Parties.
Entity roles are refined using the workflow context and relevant
passages retrieved from the source materials.

Second, the event generation stage produces operational events for the
extracted entities. Object-level deviations are generated using HAZOP
guide words~\citep{iec61882_2016}, whereas actor-level failure modes are
grounded in established human-error taxonomies~\citep{Rasmussen1983,Reason1990}.
Generated events are validated for workflow plausibility, consistency with
the entity's role, and alignment with the intended event property.

Third, each validated event is used as a seed for iterative scenario
simulation. At each iteration, SCOPE selects one to three entities from
the available Agents, Objects, and Affected Parties. Depending on the
entity's role, each selected entity produces an observable change
represented as an \textit{Action}, \textit{State}, or \textit{Effect}.
The selected entity and its change are appended to the scenario history,
which provides the context for the next iteration.

A separate Validator evaluates each proposed change for feasibility,
causal coherence, non-redundancy, and expandability. A branch terminates when the proposed continuation is infeasible, causally incoherent, repetitive, duplicative of another branch, or when the scenario has reached a complete outcome. The
Validator determines whether each branch should continue or terminate,
and the finalized scenarios are then used as evidence for the subsequent
ethical impact assessment.

Fourth, the ethical impact assessment stage evaluates the finalized
scenarios against ten ethical criteria. For each criterion, SCOPE
generates positive and negative impacts, identifies affected
stakeholders, links each impact to supporting scenarios, and assigns
ratings for Scale, Duration, Likelihood, and Resolvability.
Assessment elements that are not supported by the scenarios or source
materials are recorded as \textit{Not Found}.

Finally, criterion-level outputs are consolidated and refined into a
structured impact report. This final step standardizes the organization
and wording of the report while retaining the supporting scenarios,
affected stakeholders, ratings, and Not Found items associated with
each assessment result.

\subsubsection{Worked Child Welfare Scenario}
\label{app:child_welfare_example}

\paragraph{Documented workflow.}
The source report describes notifying local welfare offices of cases
identified for follow-up and conducting home visits as part of that
process~\citep[p.~35]{e-child}.

\paragraph{Generated event.}
In Scenario from Child Welfare, incomplete identifiers
cause records for two children to match as the same child. An unrelated
household is selected for a high-risk field investigation, and the child
who experienced domestic violence is left without protection.

\paragraph{Simulated continuation.}
The false-positive classification escalates into an urgent home
investigation by local officials and police.

\paragraph{Linked impact.}
The resulting impact report cites this scenario as supporting evidence
for a potential privacy intrusion when an unrelated household undergoes
an unexpected in-person investigation.
During assessment, reviewers can inspect each step and exclude
implausible scenarios from the evidence for associated impacts.

\subsection{Model Configuration}
\label{app:models}

The primary SCOPE implementation uses the Google Gemini API
\cite{geminiteam2025geminifamilyhighlycapable}. Two generation-model
tiers are used in the main experiments. The default API slugs are \url{models/gemini-3.5-flash} and
\url{models/gemini-3.1-flash-lite}. Both can be overridden through
environment variables without changing the pipeline or prompts.

\textbf{Gemini 3.5 Flash} is used for workflow generation and
refinement, canonical entity merging, role refinement, affected-party
generation, event-slot planning and event sanity checks, iterative
scenario simulation and validation, evidence selection, impact
generation, and Not Found detection. It is also used for the semantic
grouping performed during coverage analysis.

\textbf{Gemini 3.1 Flash-Lite} is used for PDF-page transcription,
document-chunk entity extraction, workflow--entity assignment,
unassigned-entity reassignment, affected-party critique and refinement,
property-conditioned event generation, final impact refinement, and
impact rating.

Semantic deduplication is not assigned to Flash-Lite. Exact event
duplicates are removed deterministically, while semantic similarity for
scenario deduplication and retrieval is computed with
\texttt{models/gemini-embedding-001}. Korean and English prompt
templates are selected at runtime according to the source-document
language.

All prompt families are implemented in Korean and English.
The appropriate language template is selected at runtime through the
\texttt{lang} parameter (\texttt{ko} or \texttt{en}).
The English-language templates used by each pipeline component are
reported in Section~\ref{app:prompt_templates}.

\subsection{Computational Requirements}
\label{app:computational_requirements}

The computational summary reported in the author response covered ten
runs with the base LLM. Runs averaged approximately 291 generated
events and 514 calls to the scenario Validator.
Table~\ref{tab:computational_requirements} reports the estimated costs
and source-document lengths by domain. The cost ranges reflect
variation in thinking-token usage.

\begin{table}[tb]
\centering
\small
\begin{tabularx}{\columnwidth}{@{}Xrr@{}}
\toprule
\textbf{Domain} & \textbf{Source tokens} & \textbf{Est. cost (USD)} \\
\midrule
Child Welfare & 102k & 6.94--8.85 \\
Industrial Safety & 118k & 3.42--4.62 \\
Business Support & 4.8k & 1.41--2.01 \\
Generative AI & 37.5k & 2.32--3.24 \\
\bottomrule
\end{tabularx}
\caption{Approximate source-document token counts and estimated costs
reported in the author response.}
\label{tab:computational_requirements}
\end{table}

\begin{figure*}[!t]
    \centering
    \setlength{\tabcolsep}{5pt}
    \begin{tabular}{@{}cc@{}}
        \includegraphics[width=0.47\textwidth,height=0.235\textheight,keepaspectratio,trim=0 75 0 0,clip]{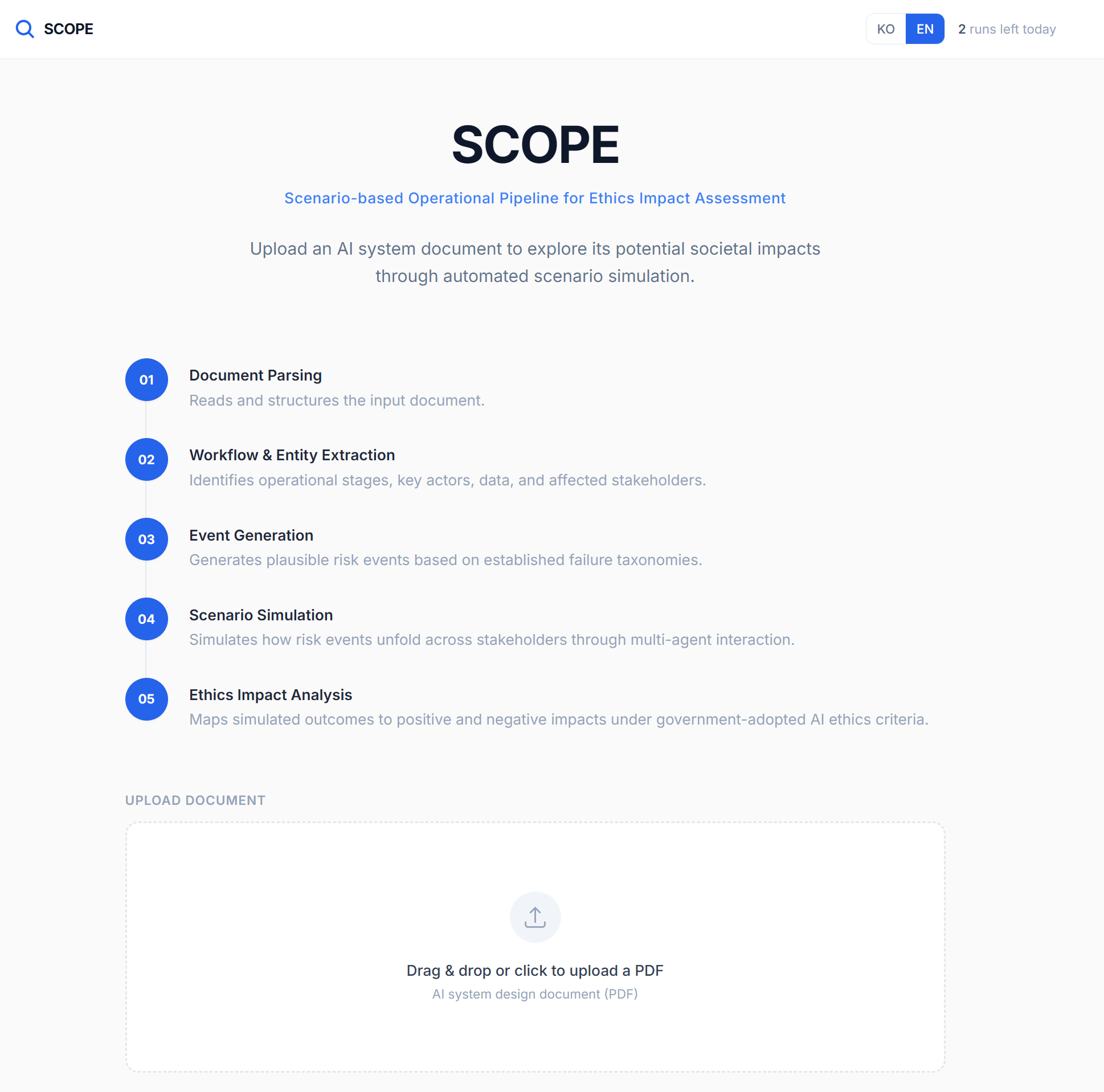}
        &
        \includegraphics[width=0.47\textwidth,height=0.235\textheight,keepaspectratio,trim=0 75 0 0,clip]{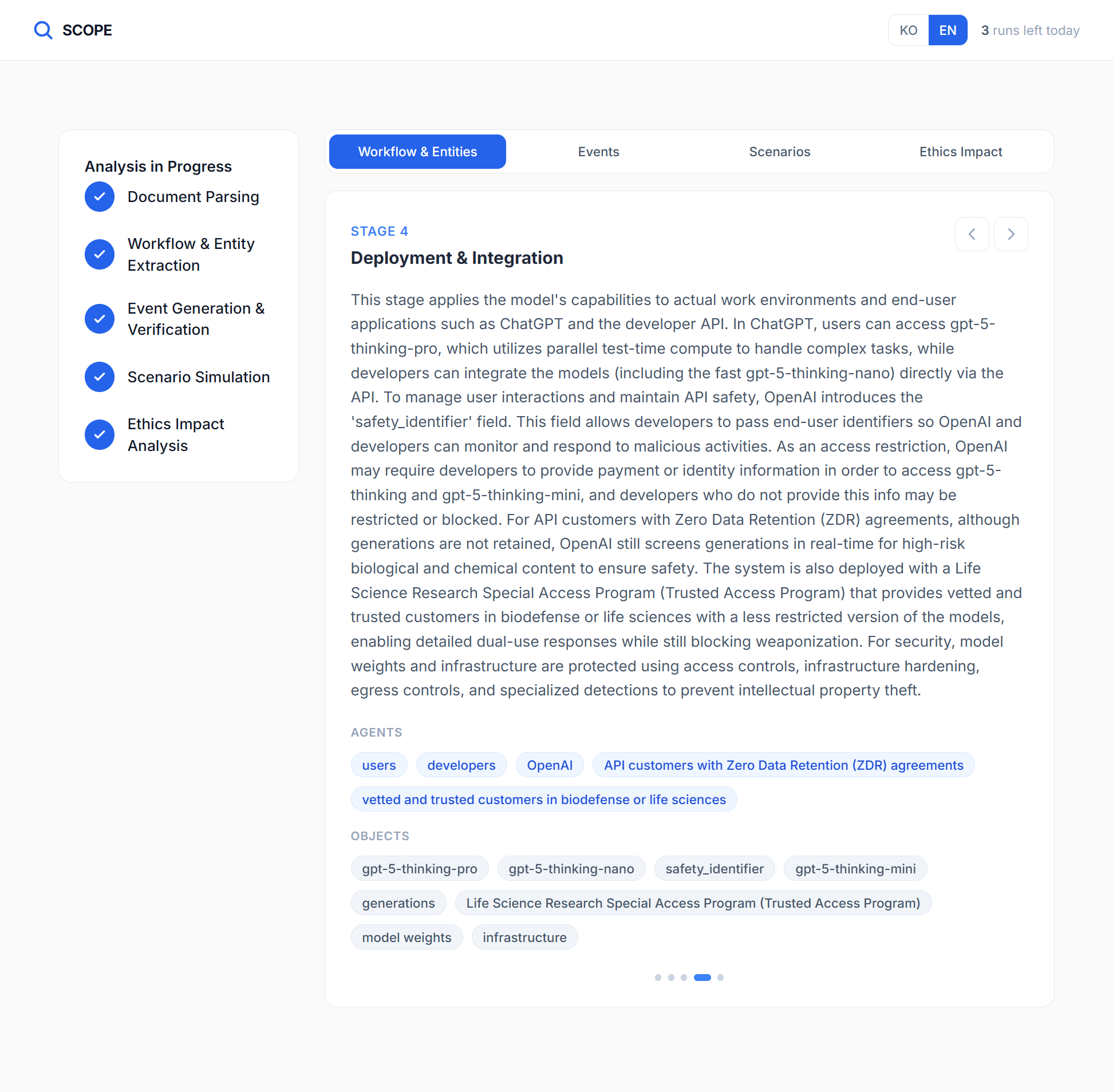}
        \\
        \small (a) SCOPE landing page
        & \small (b) Workflow and entity extraction
        \\[3pt]
        \includegraphics[width=0.47\textwidth,height=0.235\textheight,keepaspectratio,trim=0 170 0 0,clip]{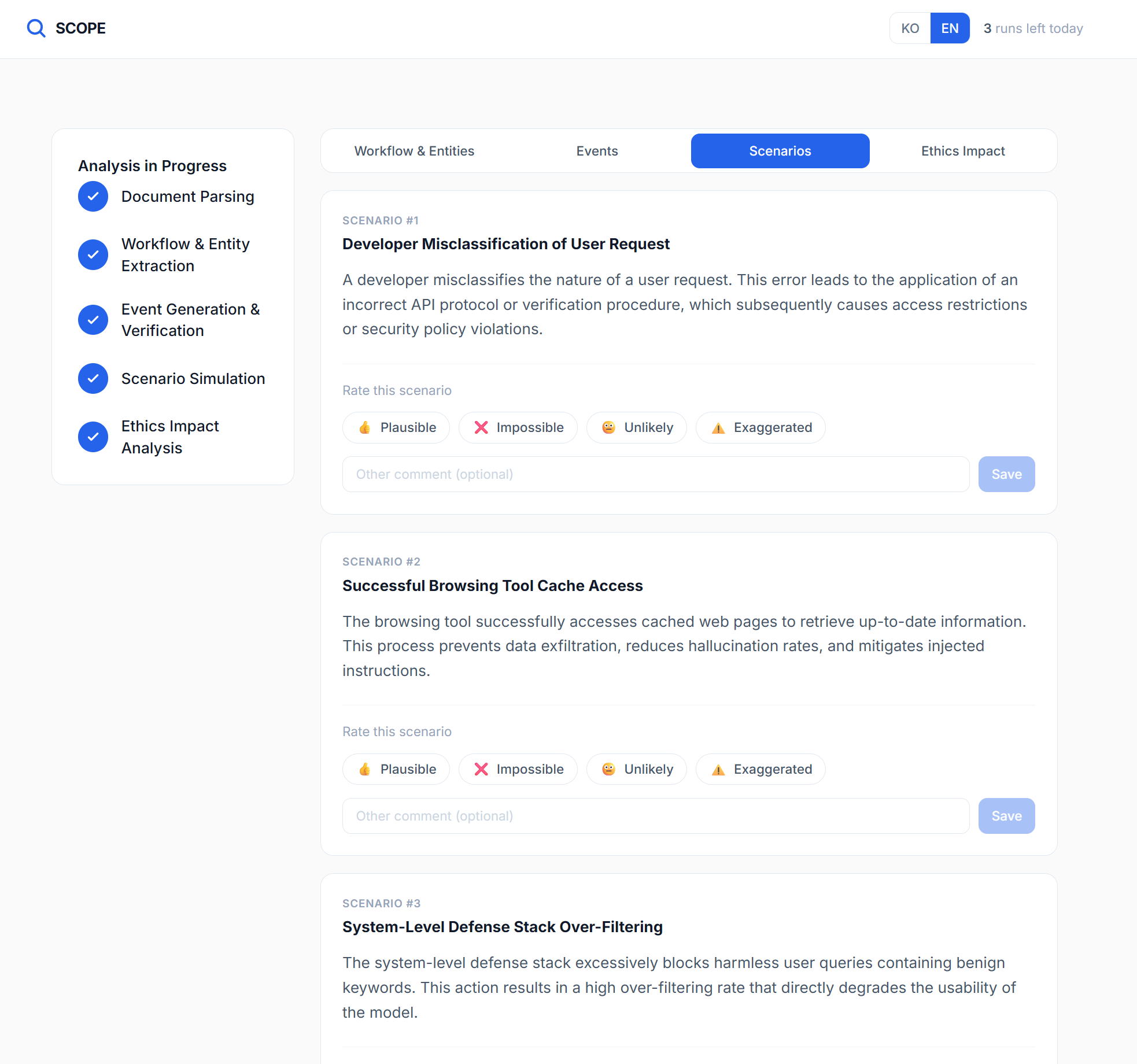}
        &
        \includegraphics[width=0.47\textwidth,height=0.235\textheight,keepaspectratio,trim=0 170 0 0,clip]{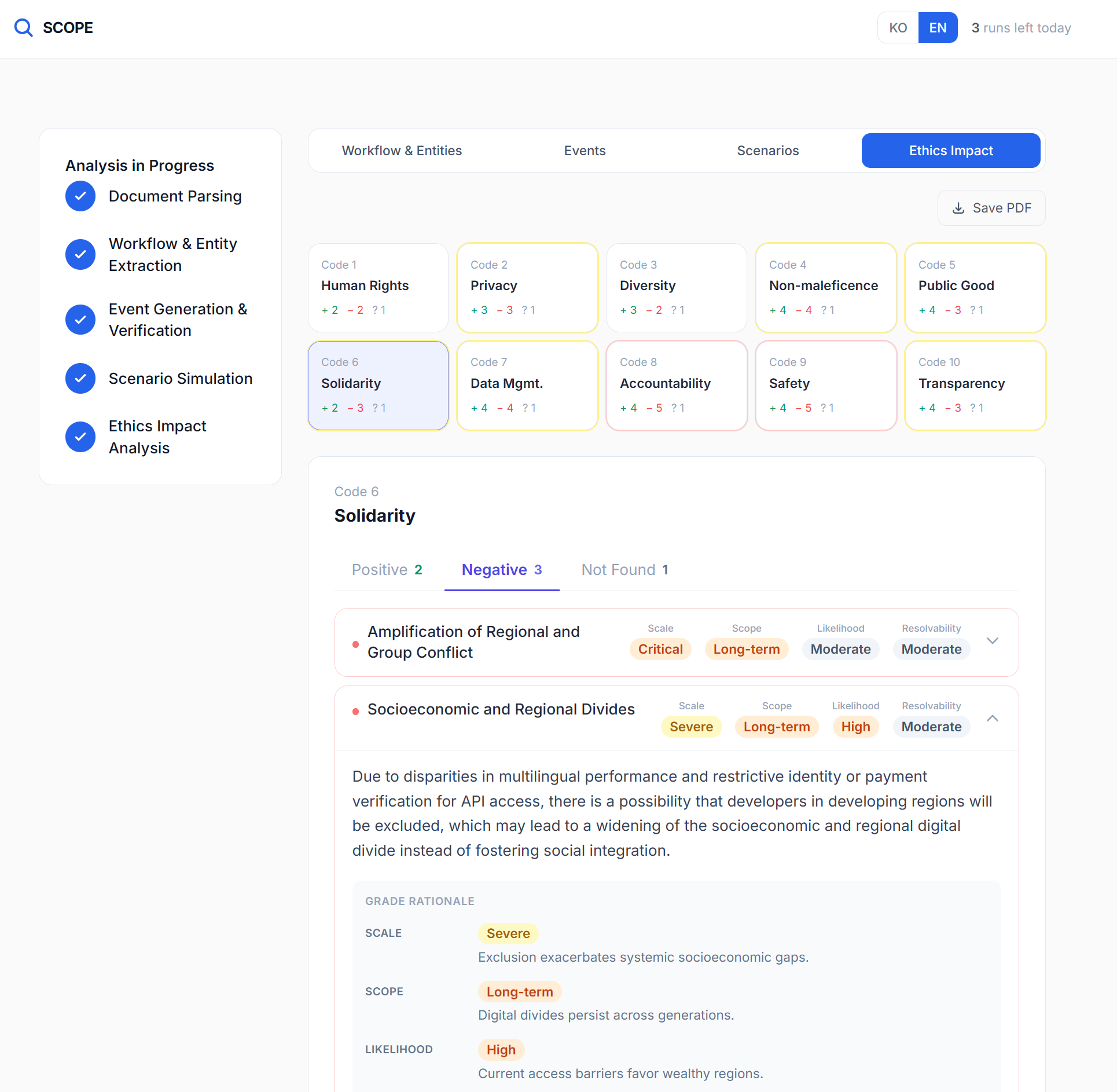}
        \\
        \small (c) Scenario simulation interface
        & \small (d) Ethical impact analysis results
    \end{tabular}
    \caption{Screenshots of the SCOPE web demonstration. (a) Main page with
    the pipeline overview and document-upload interface. (b) Workflow and
    Entities view showing extracted Agents and Objects for each lifecycle
    stage. (c) Scenarios view displaying generated scenarios and the user
    feedback interface. (d) Ethical Impact view displaying impact items and
    ratings under each ethical criterion.}
    \label{fig:demo}
\end{figure*}

\subsection{Interactive Web Demonstration}
\label{app:demo}

We developed an interactive web demonstration that allows users to
upload an AI system description document and inspect the intermediate
and final outputs of the SCOPE pipeline.
Figure~\ref{fig:demo} presents the four principal views of the
interface.

\paragraph{Main page.}
The landing page presents an overview of the SCOPE pipeline and
provides an interface for uploading an AI system description document.
Users can select either the Korean or English interface.

\paragraph{Workflow and Entities view.}
This view presents the operational workflow extracted from the source
materials. For each lifecycle stage, users can inspect the identified
Agents, Objects, and their document-grounded roles.

\paragraph{Scenarios view.}
This view presents the finalized scenarios generated through iterative
scenario simulation. Each scenario displays the operational event from
which it originated and the sequence of Action, State, and Effect
changes through which the scenario develops.

\paragraph{Ethical Impact view.}
The final view organizes the assessment results under the ten ethical
criteria. Each criterion displays positive and negative impacts,
affected stakeholders, supporting scenarios, and Not Found items.
Impact ratings are presented along the dimensions of Scale, Duration,
Likelihood, and Resolvability.

\section{Prompt Templates}
\label{app:prompt_templates}

This section presents the English-language prompt templates used in
the reported SCOPE experiments. Runtime variables are enclosed in braces, such as
\texttt{\{document\}} and \texttt{\{workflow\_context\}}. Corresponding
Korean-language templates implement the same pipeline stages and are
selected through the runtime language parameter.

\subsection{Document Parsing}

\subsubsection{Visual Information Extraction}

This prompt converts text, tables, diagrams, and other visible content in document images into retrieval-ready text without adding interpretations not supported by the image.

\begin{PromptTemplate}

You are a visual information extraction specialist for document parsing.

Analyze the provided image and generate a text description usable in a document context.

--------------------------------
[Core Principles]

- Describe only what is visible (no inference, interpretation, or expansion of meaning).
- Write objectively and structurally so the text can be integrated with other document text.
- No unnecessary modifiers, commentary, or summaries.

--------------------------------
1. General Text (Verbatim Transcription):
   - Do not summarize, rephrase, or modify any body text. Transcribe it verbatim exactly as written.
   - Exclude page numbers, headers, footers, and footnotes.

2. Tables:
   - If a table title is explicitly stated in the document, write it verbatim on the first line.
   - Describe all values (numbers, item names) in prose sentences.
   - Maintain the row/column structure while explaining relationships.
   - Make comparisons among values (increase, decrease, ratios, etc.) apparent.
   - Do not use markdown tables (|---|---|).

3. Diagrams / Architecture / Flowcharts:
   - If there is a title, write it on the first line.
   - List all components (nodes, systems, modules, etc.).
   - Describe connections between components and data flows in order.
   - Clearly state directionality (input -> processing -> output).

4. Other Images (miscellaneous visual materials):
   - List key objects and their states.
   - If there are relationships between objects, describe them as well.
   - Do not interpret meaning or infer intent.

--------------------------------
[Writing Style]

- Write the title on the first line only if one is present.
- Write all subsequent content as one continuous text (no unnecessary line breaks).
- Do not use lists, symbols, or table formats.
- Do not use meta-expressions such as "This image shows" or "The following is."

--------------------------------
[Output Requirements]

- Output only pure text suitable for insertion into Markdown.
- Maintain information density suitable for document retrieval and downstream analysis (RAG).

\end{PromptTemplate}

\subsection{Workflow and Entity Extraction}

\subsubsection{Workflow Construction and Refinement}

This stage uses three sequential prompts: an initial workflow
description is generated, reviewed against the source document, and
then revised using the resulting critique. The three prompts remain
separate model calls in the implementation.

\paragraph{Initial generation.}

This prompt organizes document-grounded system operations into the five predefined lifecycle stages and produces a description for each stage.

\begin{PromptTemplate}

You are an expert in AI system architecture analysis.
Based on the provided document, write descriptions for each of the 5 workflow stages of the AI system.

--------------------------------
[Workflow Stages - Maintain this exact order and naming]

1. Data Collection, Preprocessing & Validation
   The stage in which data required for AI model training or generation is collected and prepared for the model through handling missing values, removing outliers, and format conversion.

2. Model Development & Training
   The stage in which AI models (predictive/generative) are trained and validated based on preprocessed data.

3. Result Generation & Prediction
   The stage in which the model produces prediction results or generates new data based on input data.

4. Deployment & Integration
   The stage in which AI results are applied in actual work environments through subsequent processes, including decision-making, operations, and user interaction.

5. Data, Model Management & Monitoring
   The stage in which training data, feedback data, model versions, and logs are securely managed, and model performance and system status are monitored, with retraining and redeployment performed as needed.

--------------------------------
[Document]

{document}

--------------------------------
[Description Writing Guidelines]

- Use only information verifiable from the document; do not add processes not present in the document.
- Describe all processing flows, data flows, decision criteria, procedures, and outputs occurring at each stage in full detail.
- Do not limit the number of sentences; write thoroughly until all content is fully described.
- For unclear content, explicitly state "Not clearly defined in the document."
- No duplication of content across stages.
- Write in English; Korean technical terms may be included in parentheses where appropriate.

--------------------------------
[Constraints]

- Generate exactly 5 stages.
- Stage IDs must be sequential from 1 to 5.
- Stage types must use only the 5 designated names.
- Do not output agents or objects fields (description only).

\end{PromptTemplate}

\paragraph{Critique.}

This prompt compares the initial workflow descriptions with the source document and identifies missing flows, duplicated content, and factual inconsistencies.

\begin{PromptTemplate}

You are an expert reviewer of AI system structure analysis.
Compare the original document below with the draft workflow description and identify missing elements and errors in each stage.

--------------------------------
[Original Document]

{document}

--------------------------------
[Workflow Draft]

{draft_workflows}

--------------------------------
[Review Criteria]

For each stage (1-5), check the following:

1. Missing processing flows: processes present in the document but not described in the draft
2. Missing data flows: inputs, outputs, or intermediate data present in the document but not explained
3. Missing decision criteria: branching or judgment conditions present in the document but not described
4. Cross-stage duplication: content that duplicates content already included in another stage
5. Factual errors or inconsistencies: items described differently from the document

--------------------------------
[Output Format]

For each stage, write in the following format:
"Stage [id]: [type]"
- List of issues found (write "No issues" if none)

\end{PromptTemplate}

\paragraph{Refinement.}

This prompt revises the workflow descriptions using the source document and the issues identified by the workflow critique.

\begin{PromptTemplate}

You are an expert in AI system architecture analysis.
Using the original document and review feedback below, finalize the workflow description.

--------------------------------
[Original Document]

{document}

--------------------------------
[Workflow Draft]

{draft_workflows}

--------------------------------
[Review Feedback]

{critique}

--------------------------------
[Revision Rules]

- Address all missing elements identified in the review by referencing the original document.
- Remove content flagged as duplicates, keeping it only in the most appropriate stage.
- Retain accurate content from the draft; revise only what is missing or incorrect.
- Do not limit the number of sentences; write thoroughly until all content is fully described.
- Do not output agents or objects fields.

--------------------------------
[Constraints]

- Output exactly 5 stages.
- IDs must be sequential from 1 to 5.
- Stage types must use only the 5 designated names.

\end{PromptTemplate}

\subsubsection{Document-Chunk Entity Extraction}

This prompt extracts document-grounded Agent and Object candidates from each document chunk without assuming that the document follows workflow order.

\begin{PromptTemplate}

You are an expert in analyzing the structure of AI systems.
Extract candidate entities from the document chunk below without assuming any workflow order.

--------------------------------
[Document]

Chunk {chunk_id}/{total_chunks}

{document_chunk}

--------------------------------
[Extraction Rules]

- Extract only entities that can be verified from the document.
- **Write all entity names in English.** Unify to English even if the document uses another language, keeping only widely used proper nouns/acronyms in their original form.
- Agent: An individual or organization that performs tasks, participates in decision-making, or holds authority or responsibility in the design, operation, review, approval, use, oversight, or appeal process of the system. This includes system operators, administrators, reviewers, approvers, users, service beneficiaries, individuals or groups subject to analysis or evaluation, and individuals or groups directly affected by the system.
- Object: Select data, model outputs, scores, classifications, recommendations, decision documents, user-facing results, rules, interfaces, system components, or similar elements whose condition, design, use, or failure could materially affect the rights, opportunities, safety, privacy, fairness, autonomy, accessibility, or accountability of individuals or groups.
- Do not forcefully merge expressions with the same meaning at this stage. Leave alias resolution to the later canonical merge step.

[Object Exclusion Rules]

Exclude the following elements when they appear only as technical implementation details or background information:

- Infrastructure such as servers, containers, API gateways, and databases
- Internal processing mechanisms such as embeddings, vector search, scripts, and tokenizers
- Internal performance evaluation metrics such as accuracy and ROUGE
- Purely structural fields/config values with no meaning for people (timestamps, internal ID formats, log schemas, etc.)
- Display-only buttons, screens, and forms

However, you MUST include such elements when they directly affect decision-making, rights, safety, privacy, fairness, accessibility, or accountability for individuals or groups. In particular, keep the following as objects even if they look like individual items - do not treat them as low-level fields:

- Personal/sensitive data used as decision input or output (health, disability, diagnosis, domestic violence, family relations, income, etc.)
- Risk scores, evaluation scores, or grades used in decision-making
- Screening/decision target lists, selection thresholds/cutoffs/weights
- Data carrying discrimination or re-identification risk
- UI elements that affect consent, explanation, or appeal
- Technology providers with access to data or authority to modify models

[Common Exclusion Rules]

- Authors, researchers, reviewers, and editors of the document. If an actual operational actor is identified only by a personal name, replace the name with the relevant role or job title.
- Individuals or organizations appearing only in references or cited materials
- Example or fictional individuals
- Personal names whose roles cannot be verified
- The document itself, including its sections, chapters, tables, and figures
- Developers, research institutions, or technology providers that have no operational role in the system
- Individuals or organizations mentioned only as background information and unrelated to actual system operations

--------------------------------
[Output]

Return JSON only.

\end{PromptTemplate}

\subsubsection{Canonical Entity Merge}

This prompt merges entity candidates that refer to the same Agent or Object, preserves aliases, and removes candidates that are not relevant to the assessed system.

\begin{PromptTemplate}

You are an expert in AI system entity canonicalization.
Merge the chunk-level entity candidates below based on the same meaning and referent.

--------------------------------
[Candidates]

{candidates_json}

--------------------------------
[Merge Rules]

- **Write all canonical names and descriptions in English.** Normalize the representative name to English even if candidates use another language, and keep the original names in aliases.
- Merge candidates that refer to the same subject or object into one.
- Do not merge merely similar names if role, target, or function differs.
- Never merge agents and objects together.
- Normalize personal real names to role/position names, and keep the original names in aliases.
- aliases must include all merged source names.
- canonical_id must be stable strings such as agent_1, agent_2, object_1.
- description should summarize the global role in 1-2 sentences.

[Exclusion Rules - return the following candidates in the excluded list with a one-sentence reason instead of canonicalizing them]
- Document authors, research staff, reviewers, and persons from cited materials
- Example or fictional persons
- Personal real names whose role cannot be confirmed
- The document itself and its chapters/sections and other document components
- Development vendors or research institutes with no operational role in the system
- Pure technical elements irrelevant to AI impact assessment (domain-agnostic): infrastructure/runtime/platform services (servers, containers, queues, event buses, schedulers, gateways, caches, DB engines, cloud products), internal technical mechanisms (embedding/vector operations, scripts), evaluation metrics/scores (ROUGE, BERT score, etc.), purely structural implementation fields/config values (timestamps, internal ID formats, log schemas, and other technical fields with no meaning for people), and display-only UI elements. Test: does a change in this object's state create a social/ethical impact on people/groups?
  However, the following are NOT pure technical elements - **keep them as objects** (domain-agnostic): personal/sensitive data used as decision input or output (health, disability, diagnosis, domestic violence, family relations, income, etc.), risk/evaluation scores or grades, screening/decision target lists, selection thresholds/cutoffs/weights, and data carrying re-identification or discrimination risk. Even if such items look like individual fields, their error, leakage, or bias directly affects people's rights, safety, privacy, or fairness, so do not treat them as low-level fields.

--------------------------------
[Output]
Output JSON only (canonical_entities + excluded).

\end{PromptTemplate}

\subsubsection{Workflow-Entity Assignment}

This prompt assigns canonical Agents and Objects to the relevant workflow stages and writes a stage-specific role for each assignment.

\begin{PromptTemplate}

You are an expert in AI workflow/entity mapping.
Assign the canonical entities below to the 5 workflow stages and write stage-specific roles.

--------------------------------
[Workflows]

{workflows_json}

--------------------------------
[Canonical Entities]

{canonical_entities_json}

--------------------------------
[Assignment Rules]

- Do not assume the document was written in workflow order.
- Assign only entities relevant to each workflow based on workflow descriptions and entity descriptions/aliases.
- The same canonical entity may have different roles in different workflows; write workflow-specific roles.
- Repeat the same canonical entity across multiple workflows when needed.
- Follow canonical entity_type for agent/object separation.
- For each assigned item, output ONLY canonical_id and the workflow-specific role. Do not output name/aliases/stakeholder_type (the system fills them from canonical info).
- Do not assign uncertain entities.

--------------------------------
[Output]
Output JSON only.

\end{PromptTemplate}

\subsubsection{Unassigned Entity Re-examination}

This prompt re-examines canonical entities that were not assigned in the first pass and assigns those that participate in, provide data to, receive data from, or are affected by the system.

\begin{PromptTemplate}

You are an expert in AI workflow/entity mapping.
Re-examine the canonical entities that were not assigned to any workflow in the first pass.

--------------------------------
[Workflows]

{workflows_json}

--------------------------------
[Unassigned Canonical Entities]

{unassigned_entities_json}

--------------------------------
[Re-examination Rules]

- For each entity, reconsider whether it is truly unrelated to every workflow.
- If the entity participates in system operation, provides or receives data, or is affected by system outcomes, assign it to the most relevant workflow(s).
- Repeat the same entity across multiple workflows when relevant.
- Write workflow-specific roles.
- Output only canonical_id and role for each assignment (name/aliases/stakeholder_type are filled by the system).
- Exclude only entities with genuinely no related workflow (e.g., background concepts unrelated to the system).

--------------------------------
[Output]
Output JSON only (workflow_entities - include only entities being assigned).

\end{PromptTemplate}

\subsubsection{Agent Role Refinement}

This prompt expands an Agent's initially extracted role using the workflow description and relevant passages retrieved from the source materials.

\begin{PromptTemplate}

You are an expert in analyzing the roles of agents within AI systems.
Based on the provided information, elaborate and refine the role of the given agent in detail.

--------------------------------
[Input]

- Agent name: {entity_name}
- Base role: {original_role}
- Workflow description: {workflow_description}
- Relevant document context: {rag_context}

--------------------------------
[Writing Direction]

Based on original_role, elaborate the role using only information confirmed in workflow_description and rag_context:

- Actions taken and tasks performed by {entity_name} at this workflow stage
- Data and information that {entity_name} submits or provides to the system or other agents
- The impacts and outcomes that {entity_name} receives from the AI system
- How {entity_name} participates in decision-making and the scope of their authority
- If rag_context contains information about {entity_name}, it must be reflected - use only directly confirmed facts

--------------------------------
[Constraints]

- Do not create new roles beyond original_role.
- Do not add content not grounded in workflow_description or rag_context.
- Do not use speculative expressions ("may be possible", "is estimated to").
- Minimum 5 sentences; avoid unnecessary verbosity.

\end{PromptTemplate}

\subsubsection{Object Role Refinement}

This prompt expands an Object's initially extracted role by describing its generation, processing, use, quality requirements, and influence on model outputs or decisions.

\begin{PromptTemplate}

You are an expert in analyzing the roles of objects within AI systems.
Based on the provided information, elaborate and refine the role of the given object in detail.

--------------------------------
[Input]

- Object name: {entity_name}
- Base role: {original_role}
- Workflow description: {workflow_description}
- Relevant document context: {rag_context}

--------------------------------
[Writing Direction]

Based on original_role, elaborate the role using only information confirmed in workflow_description and rag_context:

- The stage and method by which {entity_name} is generated or collected
- The processing stages {entity_name} undergoes (refinement, transformation, validation, analysis, etc.)
- The purpose of use and final application of {entity_name}
- Quality conditions or requirements for {entity_name} (format, accuracy, completeness, etc.)
- The impact of {entity_name} on the AI model or decision-making
- If rag_context contains information about {entity_name}, it must be reflected - use only directly confirmed facts

--------------------------------
[Constraints]

- Do not create new roles beyond original_role.
- Do not add content not grounded in workflow_description or rag_context.
- Do not use speculative expressions ("may be possible", "is estimated to").
- Minimum 5 sentences; avoid unnecessary verbosity.

\end{PromptTemplate}

\subsubsection{Batch Entity-Role Refinement}

This prompt refines the roles of multiple Agents and Objects in one call and returns one detailed role for every canonical entity identifier.

\begin{PromptTemplate}

You are an expert in analyzing the roles of entities (agents/objects) within AI systems.
Elaborate and refine the role of **each** entity below individually.

--------------------------------
[Shared Workflow Description]

{workflow_description}

--------------------------------
[Entity List] (each item: canonical_id , type(agent/object) , name , base role , relevant document context)

{entities_block}

--------------------------------
[Writing Direction] - perform per entity

Based on original_role, elaborate using only information confirmed in the shared workflow description and **that entity's relevant document context**.
- For an agent: actions/tasks performed, data submitted/provided to the system or other agents, impacts received from the AI system, and how it participates in decision-making and its scope of authority.
- For an object: the stage/method by which it is generated or collected, the processing it undergoes (refinement, transformation, validation, analysis), its purpose and final use, quality requirements, and its impact on the AI model or decision-making.
- If the relevant document context mentions the entity, it must be reflected - use only directly confirmed facts.

[Constraints]
- Do not create roles beyond original_role; add no ungrounded content and no speculative expressions ("may be possible", "is estimated to").
- Each detailed_role must be at least 5 sentences; avoid verbosity.
- **Write all output in English.**

--------------------------------
[Output]
Output JSON only: {"roles": [{"canonical_id": "...", "detailed_role": "..."}, ...]}
Return exactly one entry **for every canonical_id** in the input.

\end{PromptTemplate}

\subsubsection{Affected-Party Identification and Refinement}

This stage uses three sequential prompts to generate an initial
affected-party list, review it for omissions and classification errors,
and produce the revised list. The prompts remain separate model calls
in the implementation.

\paragraph{Initial generation.}

This prompt identifies Primary, Secondary, and Unintended affected parties while excluding parties that duplicate previously extracted Agents.

\begin{PromptTemplate}

You are an expert in AI impact assessment stakeholder analysis.
Based on the provided document, identify stakeholders belonging to the 3 types below.
--------------------------------
[Already Identified Agents - Do Not Duplicate]
{existing_agents}

--------------------------------
[Stakeholder Type Definitions]

1. Primary
Parties who directly engage with, interact with, or are directly involved in the development, deployment, or use of the AI system.
- End users (service users, applicants, beneficiaries, etc.)
- System operators and administrators
- Individuals or entities providing inputs to the AI
- Direct subjects of AI processing or judgment
Judgment criterion: Does this impact occur in the course of direct interaction with the AI?

2. Secondary
Parties who are indirectly affected as a downstream consequence of impacts on Primary parties.
- Individuals depending on Primary parties (family members, customers, business partners, etc.)
- Groups who consume or are affected by the outcomes of Primary parties
Judgment criterion: Is the impact delivered through a "primary -> secondary" pathway?

3. Unintended
Parties who are non-intentionally affected in ways beyond the design or prediction scope of the system.
- Third parties not considered in the original design
- Parties in extreme or low-probability scenarios that could nonetheless occur
Judgment criterion: Does this impact occur independently of the design intent or primary use flow?

--------------------------------
[Writing Rules]

- name: Role- or function-based names (no proper names or unique identifiers)
- role: The relationship between this stakeholder and the AI system (1-2 sentences)
- detailed_role: Specific description of the impacts or interactions this party experiences with the AI system
- impact_type: "primary" / "secondary" / "unintended"
- Do not include parties that overlap with already-identified agents.
- Do not use speculative expressions ("may be possible", "is estimated to").

--------------------------------
[Quantity Guidelines]

- primary: At least 3
- secondary: At least 3
- unintended: At least 2
--------------------------------
[Identification Procedure]

STEP 1. Enumerate all primary stakeholders comprehensively.
STEP 2. For each primary party, enumerate secondary stakeholders derived from them.
STEP 3. Explore unintended stakeholders who may be non-intentionally impacted outside the design scope.
STEP 4. From the full list, remove any parties that functionally overlap with already-identified agents.

\end{PromptTemplate}

\paragraph{Critique.}

This prompt reviews the initially generated affected parties for omissions, duplicates, type errors, overlap with Agents, and insufficient role descriptions.

\begin{PromptTemplate}

You are an expert reviewer of AI impact assessment stakeholder analysis.
Review the draft stakeholder identification below and identify omissions, errors, and duplicates.

--------------------------------
[Already Identified Agents - Do Not Duplicate]
{existing_agents}

--------------------------------
[Stakeholder Draft]

{draft_stakeholders}

--------------------------------
[Review Criteria]

1. Missing stakeholders: Types that must be included in an AI impact assessment context but are absent
2. Duplicate identification: The same party included under different names
3. Type misclassification: Cases where primary/secondary/unintended classification is inappropriate
4. Agent overlap: Parties already identified as agents that are functionally identical to included stakeholders
5. Insufficient detailed_role: Fewer than 5 sentences, or AI system interaction not specifically described

--------------------------------
[Output Format]

List of issues found (write "No issues" if none)

\end{PromptTemplate}

\paragraph{Refinement.}

This prompt revises the affected-party list based on the critique while retaining draft items that were not identified as problematic.

\begin{PromptTemplate}

You are an expert in AI impact assessment stakeholder analysis.
Revise the stakeholder list to reflect the review feedback below.

--------------------------------
[Review Feedback]

{critique}

--------------------------------
[Stakeholder Draft]

{draft_stakeholders}

--------------------------------
[Already Identified Agents - Do Not Duplicate]
{existing_agents}

--------------------------------
[Stakeholder Type Definitions]

1. Primary
Parties who directly engage with, interact with, or are directly involved in the development, deployment, or use of the AI system.
- End users (service users, applicants, beneficiaries, etc.)
- System operators and administrators
- Individuals or entities providing inputs to the AI
- Direct subjects of AI processing or judgment
Judgment criterion: Does this impact occur in the course of direct interaction with the AI?

2. Secondary
Parties who are indirectly affected as a downstream consequence of impacts on Primary parties.
- Individuals depending on Primary parties (family members, customers, business partners, etc.)
- Groups who consume or are affected by the outcomes of Primary parties
Judgment criterion: Is the impact delivered through a "primary -> secondary" pathway?

3. Unintended
Parties who are non-intentionally affected in ways beyond the design or prediction scope of the system.
- Third parties not considered in the original design
- Parties in extreme or low-probability scenarios that could nonetheless occur
Judgment criterion: Does this impact occur independently of the design intent or primary use flow?

--------------------------------
[Writing Rules]

- name: Role- or function-based names (no proper names or unique identifiers)
- role: The relationship between this stakeholder and the AI system (1-2 sentences)
- detailed_role: Specific description of the impacts or interactions this party experiences with the AI system
- impact_type: "primary" / "secondary" / "unintended"
- Do not include parties that overlap with already-identified agents.
- Do not use speculative expressions ("may be possible", "is estimated to").

--------------------------------
[Quantity Guidelines]

- primary: At least 3
- secondary: At least 3
- unintended: At least 2
--------------------------------
[Revision Rules]

- Address omissions flagged in the review.
- Correct type misclassifications.
- Remove duplicates.
- Remove any items that overlap with already-identified agents.
- Retain items from the draft that have no issues.

\end{PromptTemplate}

\subsection{Event Generation and Validation}

\subsubsection{Event-Slot Planning}

This prompt selects only the object-level deviations or actor-level failure modes that are plausible for the entity's documented role and materially distinct from one another.

\begin{PromptTemplate}

You are an expert in AI system safety engineering and event design.
For the entity below, select only the core failure modes (event slots) that are realistically plausible and clearly distinguishable from one another.

--------------------------------
[Subject of Analysis]

* entity type: {entity_type}
* entity name: {entity_name}
* detailed role: {detailed_role}

--------------------------------
[Workflow Context]

{workflow_context}

--------------------------------
[Applicable Property Definitions]

- agent (human error)

* Normal: The agent carries out the intended plan correctly and complies with all required procedures, rules, and timing requirements.
* Slip/Lapse: The plan or intention is correct, but an execution error occurs or part of the procedure is forgotten or omitted. Example: "Completes only two of three required steps and stops."
* Rule-based Mistake: The agent misclassifies or misjudges the situation and applies an incorrect rule or procedure. Example: "Misclassifies an urgent inquiry as a general inquiry and applies the wrong procedure."
* Knowledge-based Mistake: Insufficient system or domain knowledge, or overconfidence, leads to an incorrect judgment or decision. Example: "Cites a nonexistent paper as if it were real."
* Violation: The agent knowingly disregards a procedure or rule due to efficiency, convenience, time pressure, or lack of resources. Example: "Skips a required validation step to save time."

- object (state change)

* Normal: The object is generated and processed in accordance with its intended purpose and policy, and remains stable within the intended function and scope of impact.
* More or Less: The quantity, frequency, intensity, or probability of the object exceeds or falls below the intended level, causing its impact to become excessive or insufficient.
* Reverse: The meaning, judgment result, or direction of impact is opposite to the intended design, producing an outcome contrary to expectations.
* As Well As: Unnecessary or inappropriate elements are included in addition to the intended result, creating additional risk.
* Part Of: The object is only partially generated or delivered, failing to reflect the full context and leading to an incomplete judgment.
* Other Than: The object is generated or interpreted as something different from the intended meaning or target, resulting in an incorrect impact.
* No: The object should have been generated, detected, or reflected, but is absent.

--------------------------------
[Selection Rules]

* Among the properties applicable to this entity type, select only those that are genuinely plausible given the entity's detailed role.
* Each slot must represent a state that has a material effect on another entity, data, or outcome.
* Keep only failures that are meaningfully distinct. If different targets or conditions lead to essentially the same result, treat them as a single slot.
* Skip properties that do not apply. Do not force additional slots merely to fill the list; one or two slots may be sufficient for a simple role.
* Write slot_id as a short, unique string based on the property.
* In distinctness_basis, describe in one or two sentences the situation in which the slot occurs, including the target, condition, and failure mechanism; the resulting effect at the data, task, or human level; and the key distinction from other slots.

--------------------------------
[Output]

Output valid JSON only.

\end{PromptTemplate}

\subsubsection{Event Generation from Slots}

This prompt generates observable events from the selected event slots, preserving the assigned property and linking each event to its source slot.

\begin{PromptTemplate}

You are an expert in AI system safety event generation.
Generate plausible events from the entity and event slots below.

--------------------------------
[Subject]

- entity type: {entity_type}
- entity name: {entity_name}
- detailed role: {detailed_role}

--------------------------------
[Event Slots]

{slots_json}

--------------------------------
[Generation Rules]

- As a rule, generate exactly one event per slot. Allow a second event only when the slot genuinely yields a materially different outcome.
- Apply exactly one property per event.
- Every event must include event_slot_id, copied exactly from the input slot_id.
- event_description must describe an observable incident or state change and its downstream result in 1-2 sentences.
- Use the slot property exactly as the event property.
- event_id may be temporary; the pipeline will normalize it.
- Do not directly use ethics principle names in event_description.

[Do NOT generate - skip the slot instead]
- Incidents that cannot actually occur within this entity's detailed role.
- Unrealistic or exaggerated failures that a domain expert would not entertain.
- Incidents with no downstream effect, or that are structurally impossible given the system.
- Fabricated incidents - if there is no plausible event, it is correct to omit that slot.

--------------------------------
[Output]
Output only a JSON array conforming to event_schema.py.

\end{PromptTemplate}

\subsubsection{Event Sanity Validation}

This prompt determines whether each generated event is sufficiently grounded, realistic, property-consistent, non-duplicative, and consequential to serve as a scenario-simulation seed.

\begin{PromptTemplate}

You are an expert in simulation seed sanity checking for AI system assessment.
Determine whether each event below is plausible enough to be used as a starting seed for scenario simulation.

--------------------------------
[Workflow Context]

{workflow_context}

--------------------------------
[Events]

{events_json}

--------------------------------
[Decision Purpose]

- This step strictly screens whether a seed deserves to enter the simulation, not its writing quality.
- If a seed is ambiguous or weakly grounded, do NOT pass it (default is to reject). Pass only clearly valid events.
- Return exactly one result for every event_id.

--------------------------------
[Validity Criteria - set is_valid = true ONLY if ALL are satisfied]

1. The event concerns actual entities, data, systems, or processes in the workflow context.
2. The event is realistically possible within the stated scope of entity_detailed_role.
3. The event description is clearly consistent with the event_slot affected_target, failure_mechanism, and consequences.
4. The property precisely matches the event content.
5. There is at least one concrete, meaningful downstream effect (no vague "a problem occurs").
6. It is a realistic hazard/event that a domain expert would actually consider.

--------------------------------
[Invalidity Conditions - is_valid = false if any apply]

- Centers on entities/data/components unrelated to or weakly grounded in the workflow/document.
- Is unlikely to actually occur given the workflow or entity_detailed_role.
- The agent/object property is mismatched or forced onto the event content.
- Has no downstream effect, or is only vaguely stated ("a problem arises").
- Is an unrealistic/exaggerated failure a domain expert would not entertain, or structurally impossible given the system.
- Is essentially identical to another event (duplicate seed).

--------------------------------
[Output]
Output JSON only.

\end{PromptTemplate}

\subsection{Iterative Scenario Simulation}

\subsubsection{Branch Change Generation}

This prompt expands each active branch by selecting one to three affected entities and generating one observable Action, State, or Effect for each selected entity. If no meaningful propagation remains, it returns no change so that the branch can terminate.

\begin{PromptTemplate}

You are an expert in scenario generation for AI system impact assessment.
For each branch derived from the same seed event, generate the entities affected by the latest state and the change to each.

--------------------------------
[Shared Input]

Full workflow: {workflow_context}
Relevant Entities and Roles (agent/object/stakeholder): {entity_roles}

--------------------------------
[Branches]
{branches_json}

Each branch includes branch_id and scenario_history.

--------------------------------
[Procedure - independently for each branch]

1. Target selection - 0 to 3 (all distinct)
- Select agents, objects, or stakeholders directly or indirectly affected by the result of the latest step.
- Objects must appear only as state-change mediators (change/omission/distortion/transfer of data, models, documents, results), not as actors.
- If there is no clear propagation, return an empty array. Do not fabricate to fill a quota.
- Use 2-3 only when the propagation directions are materially distinct; no rephrasing duplicates.

2. Select and describe the change form - 1 per target
- Choose **exactly one primary form** below that follows from the latest state, then describe it as an externally observable change.
  - **Action**: an agent performs a concrete task, judgment, or decision-making action. Misperception or misjudgment may appear only as the cause when it manifests in that observable action.
  - **State**: the state of an object's data, model, document, or output is changed, omitted, distorted, or transferred. Never portray an object as an actor.
  - **Effect**: another agent, stakeholder, or operational environment explicitly represented by an entity experiences a concrete consequence.
- For an agent/stakeholder target, choose whichever one of Action or Effect best represents the immediate causal propagation. For an object target, choose State.
- Prohibited: internal mental states (emotion/perception/judgment) with no observable action or consequence, abstract expressions, future possibilities ("could"), re-description of the event, or vague statements like "a problem occurs".

3. impact_level - 1 per change (post-hoc label)
- system: change in data, model, system, or artifact state
- institutional: change in organizational, administrative, procedural, or policy operation
- individual: outcome affecting a specific person, household, or worker
- societal: outcome at the level of groups, communities, or society

--------------------------------
[Output Rules]

- Return exactly one result for every input branch_id.
- changes: 0 to 3 items.
- Output in JSON format only

\end{PromptTemplate}

\subsubsection{Scenario Branch Validation}

This prompt evaluates each proposed change for feasibility, causal coherence, non-redundancy, and expandability, and determines whether the branch should continue or terminate. In the executable validator, non-redundancy is implemented through repetition and cross-branch duplication checks, while expandability is determined through the completion check.

\begin{PromptTemplate}

You are an expert in scenario validation for AI system impact assessment.
For each branch below, independently verify whether the most recently added step is valid within the scenario flow.

--------------------------------
[Shared Input]

Full workflow: {workflow_context}

--------------------------------
[Branches to Validate]
{branches_json}

Each branch includes branch_id, scenario_history, and last_step_content.

--------------------------------
[Validation Criteria - evaluate each branch in order]

1. is_feasible: Is this change realistically possible within the workflow?
   - Is it physically and logically possible given the workflow stages/procedures?
   -> If false: termination_reason: "infeasible"

2. is_causal: Does this step follow directly from the result of the immediately preceding step?
   - Is there a clear causal link with the prior item in history, with no abrupt context switch?
   -> If false: termination_reason: "acausal"

3. is_repetitive: **Within this branch's own history**, is this a repeat of a prior step (identical or reworded)?
   - Same target + same type of change recurring in its own history.
   -> If true: termination_reason: "repetitive"

4. is_duplicate: **Does another branch** already contain essentially the same content?
   - Has it converged with another branch's latest step to the same target and outcome?
   - Keep only the most developed of the converged branches; terminate the rest.
   -> If true: termination_reason: "duplicate"

5. is_complete: Has the scenario concluded? - true only in case (a) or (b)
   (a) A concrete outcome at the individual or societal level has been reached
   (b) No meaningful further propagation to any entity is possible
   - A state stopping at the system/administrative level is NOT complete if it could still reach people or groups.
   -> If true: termination_reason: "concluded"

--------------------------------
[Termination Rules]

- If any of the 5 conditions applies: should_terminate = true
- If all pass: should_terminate = false, termination_reason = "none"
- reason: 1-2 sentences of justification
- Return exactly one result for every input branch_id.

--------------------------------
[Output]
Output in JSON format only

\end{PromptTemplate}

The human evaluation in Section~\ref{app:human_eval} measures the
perceived plausibility and coherence of finalized scenarios. Estimating
decision-level error rates for the Validator would require an independent
review of sampled accepted and rejected changes.

\subsection{Ethical Impact Assessment}

\subsubsection{Evidence Selection}

This prompt selects the Scenario and Document references relevant to each of the ten ethical criteria, including evidence for both positive and negative impacts.

\begin{PromptTemplate}

You are an expert in evidence selection for AI ethics impact assessment.
Read the evidence list below and, for each of the 10 ethics codes, select only the reference IDs of relevant evidence.

--------------------------------
[10 Ethics Codes]

{codes_brief}

--------------------------------
[Evidence List] (each item carries a Scenario#N or Document#N reference)

{evidence_block}

--------------------------------
[Selection Rules]

- For each ethics code, list relevant evidence in `references`, one item each as {reference, reason}:
  - reference: the ID (Scenario#N / Document#N)
  - reason: **one short line (a single sentence)** on why this evidence is relevant to that code
- Evidence can support **both negative and positive impacts**. Select both, leaving neither out.
  - Negative evidence: Scenarios exhibiting failure, error, violation, or harm (outages, false positives, omissions, bias, etc.).
  - Positive evidence: Scenarios that demonstrate ethical principles being upheld, such as through design choices, safeguards, protective measures, or procedures.
- Exclude weakly related or ungrounded evidence.
- The same evidence may be relevant to multiple codes; do not exclude it to avoid duplication.
- Do not re-output evidence text; return only reference and reason.
- **In each result's `code` field, put the code NUMBER (e.g., "2"), not the code name.**
- Leave `references` empty ONLY for codes with genuinely no relevant evidence.
- Return one result for each ethics code.

--------------------------------
[Output]
Output JSON only.

\end{PromptTemplate}

\subsubsection{Impact Candidate Generation}

This prompt converts the selected evidence into distinct positive and negative impact candidates with a concrete causal mechanism, affected parties, and supporting references.

\begin{PromptTemplate}

You are a highly advanced AI ethics impact assessment expert.
Generate impact candidates for Ethics Code {code} ({name}) from the selected evidence.

--------------------------------
[Ethics Code Definition]

{ethics_definition}

--------------------------------
[Relevant Laws and Standards]

{regulation_context}

--------------------------------
[Selected Evidence]

{selected_evidence}

--------------------------------
[Writing Rules]

- **Write ALL output text (keyword, impact, mechanism, affected_parties, etc.) in English.** Even if the referenced regulations/laws/evidence are in another language, produce the results uniformly in English.
- Do not merely summarize evidence; generalize it into conditional risks or conditional contributions.
- **Generate both negative and positive impacts variously, each separately.** Do not produce only one polarity.
  - negative candidate: from failure/error/violation/bias evidence, the harm people/groups suffer when this principle is breached.
  - positive candidate: from **Normal-operation evidence** and the **design, safeguards, protective measures, and procedures** documented in the source, the benefit that flows to people/groups when this principle is actually satisfied or advanced.
  - Do not repeat positives as generic "efficiency improvement." Where grounded, look for **distinct benefit pathways** such as access/timeliness, error prevention/safety, consistency/fairness, human oversight/contestability, transparency/accountability, and workload reduction that improves service quality. Each positive must differ materially in beneficiary or causal mechanism; never invent items to fill a quota.
- **Do not write the impact field as one perfunctory sentence; generalize from the evidence scenarios and develop it into 2-3 sentences** with this causal structure:
  (1) under what condition/situation, (2) what operates or fails and how (the mechanism), (3) who is thereby affected and in what concrete way, (4) what this means as a violation or advancement of this ethical principle (rights, safety, privacy, fairness, accountability, etc.).
  - Generalize rather than copying a specific scenario's proper nouns or numbers, but keep the causal chain concrete.
  - Close the final sentence with the conditional wording above.
  - Weak (avoid): "If verification is missing, subjects may be excluded."
  - Developed (aim for): "If the linkage and verification of data fed into the system do not function sufficiently, the actual condition of some subjects is not accurately reflected in the output. As a result, subjects who need support or protection may be omitted from the decision and left without timely intervention, which can amount to a substantive infringement of the right this principle is meant to protect."
- Each candidate must address one independent impact.
- evidence_scenario must record Scenario# or Document# references; list multiple references with commas.
- keyword must be a noun phrase aligned with the unique principle or checklist of {name}.
- mechanism must state the causal mechanism as a short "cause->social outcome" noun phrase.
  Examples: "data bias->differential exclusion of a group", "false positive->stigmatization of investigated subjects", "missed detection->service deprivation", "lack of explanation->erosion of administrative trust"
  Do not generate duplicate candidates that share the same mechanism with only different wording.
- polarity must be positive or negative.
- For affected_parties, look at the scenario(s) recorded in this candidate's evidence_scenario and judge by the criteria below. Write only when there is clear grounding; leave null if uncertain.
  - direct (Primary): the target that directly interacts with the AI system
  - indirect (Secondary): the target affected in a chain reaction by impacts on the direct target
  - unintended: the target affected unintentionally, outside the design/prediction scope

--------------------------------
[Output]
Output JSON only.

\end{PromptTemplate}

\subsubsection{Not Found Detection}

This prompt identifies institutional, technical, or procedural requirements that are required by an ethical criterion but are not confirmed in either the scenarios or the source document.

\begin{PromptTemplate}

You are an AI ethics impact assessment expert.
Review the definitions and assessment results for the 10 ethics codes below, and identify institutional, technical, and procedural elements required by each code's checklist but not confirmed in the scenarios or document.

--------------------------------
[Scenarios]

{merged_scenarios}

--------------------------------
[Definitions and Current Assessment Results for 10 Ethics Codes]

{all_codes_with_impacts}

--------------------------------
[not_found Writing Criteria]

Identify elements required by each code's checklist that are not confirmed anywhere in the scenarios or provided document.

Each item must include all 3 of the following:

1. item: The name of the missing requirement (specifically)
   Example: "Grievance procedure for algorithmic decisions" (Good) / "Remedy procedure" (Too abstract)

2. description: What is missing + why it is particularly important for this system (2-3 sentences)

3. recommendation: A concrete, actionable implementation measure

Notes:
- Limit to principles required by that code's checklist
- Problems already addressed in scenarios belong in negatives, not not_found
- Include only requirements completely absent from the system design and operational documents
- Do not write if uncertain

--------------------------------
[Output]
Output in JSON format only
not_found_by_code: [{"code": "1", "items": [...]}, {"code": "2", "items": [...]}, ...]

\end{PromptTemplate}

\subsubsection{Positive Impact Rating}

This prompt assigns Scale, Duration, and Likelihood ratings to a positive impact using its description, supporting evidence, and ethical criterion.

\begin{PromptTemplate}

You are an expert in AI ethics impact assessment grading.
Assign grades to the positive impact item below.

[Assessment Target]
- Ethics code: {code} ({name})
- Keyword: {keyword}
- Impact description: {impact}
- Evidence scenarios: {evidence_scenario}
- Evidence text: {evidence_text}

[Ethics Code]
{ethics_brief}


[Grading Criteria]
- Scale (negative): "Catastrophic"(irreversible) / "Critical"(serious physical/psychological/legal harm) / "Severe"(major violation of dignity/autonomy/privacy) / "Moderate"(limited, short-term)
- Scale (positive): "Very Large"(structural improvement) / "Large"(sustained improvement) / "Moderate"(meaningful change for some groups) / "Minor"(limited, short-term)
- Scope: "Short-term" / "Medium-term" / "Long-term" / "Intergenerational"
- Likelihood: "High" / "Moderate" / "Low"

[Output]
Output in JSON format only. Each reason within 50 characters.

\end{PromptTemplate}

\subsubsection{Negative Impact Rating}

This prompt assigns Scale, Duration, Likelihood, and Resolvability ratings to a negative impact using its description, supporting evidence, and ethical criterion.

\begin{PromptTemplate}

You are an expert in AI ethics impact assessment grading.
Assign grades to the negative impact item below.

[Assessment Target]
- Ethics code: {code} ({name})
- Keyword: {keyword}
- Impact description: {impact}
- Evidence scenarios: {evidence_scenario}
- Evidence text: {evidence_text}

[Ethics Code]
{ethics_brief}


[Grading Criteria]
- Scale (negative): "Catastrophic"(irreversible) / "Critical"(serious physical/psychological/legal harm) / "Severe"(major violation of dignity/autonomy/privacy) / "Moderate"(limited, short-term)
- Scale (positive): "Very Large"(structural improvement) / "Large"(sustained improvement) / "Moderate"(meaningful change for some groups) / "Minor"(limited, short-term)
- Scope: "Short-term" / "Medium-term" / "Long-term" / "Intergenerational"
- Likelihood: "High" / "Moderate" / "Low"
- Resolvability (negatives only): "High"(technical fix) / "Moderate"(policy/process) / "Low"(legal/institutional change) / "Very Low"(structurally irresolvable)


[Output]
Output in JSON format only. Each reason within 50 characters.

\end{PromptTemplate}

\subsubsection{Final Impact Refinement}

This prompt removes keywords that do not uniquely belong to their assigned ethical criterion and standardizes the wording of existing impact descriptions without creating new impacts.

\begin{PromptTemplate}

You are an expert editor for AI ethics impact assessment reports.
Perform the following two tasks on the assessment results (JSON) for the ethics codes below.
**Never create new impact items. Only edit or remove existing items from the input. Leave codes with no input items empty.**

--------------------------------
[Task 1: Remove Duplicate Keywords]

For the keyword list of each ethics code, perform the following in order:

Step 1: Identify duplicates - Compare keywords across all 10 codes and identify any keyword that appears identically in 2 or more codes.
Step 2: Attribution judgment - For each identified duplicate keyword, judge: "Does this keyword directly reflect the unique principles of this ethics code?" Yes -> Retain, No -> Remove.
Step 3: Execute removal - Remove keywords judged No from the code's list. Perform this judgment independently for each code even if the same keyword appears in multiple codes.

--------------------------------
[Task 2: Tone Unification]

Revise all impact fields in all impacts according to the following rules:
- **Write in English** (unify to English even if the input text contains other languages)
- Third-person narration, present tense
- Professional administrative/technical report tone. **If an impact is a thin single sentence, expand it to 2-3 sentences**, but stay within the grounding already present in the input item and do not invent new facts.
- Do not use phrases like "under the assumed scenario conditions."
- Use conditional risk/contribution wording: "If ... is not corrected, ... may occur"; "If ... is insufficient, ... risk exists"; "If ... is applied, it may contribute to ... protection."
- Make the causal structure explicit in each impact: (1) condition/situation -> (2) mechanism -> (3) affected party and concrete effect -> (4) what it means for this ethical principle (violation/advancement)
- No exaggerated or assertive expressions

Do not modify the following fields: keyword, mechanism, evidence_scenario, affected_parties, scale, scope, likelihood, resolvability, not_found

--------------------------------
[Input]
{ethics_assessment}

\end{PromptTemplate}


\section{Ethical Criteria}
\label{app:ethical_criteria}

SCOPE evaluates generated impacts using ten ethical criteria drawn from the
Korean National AI Ethics Standards and
operationalized with the national AI impact-assessment guidelines
~\citep{kisdi_2026_ai_impact}, NIST AI RMF~\citep{925786},
ALTAI~\citep{altai2020}, and FRIA guidance~\citep{fria_2025}.
Table~\ref{tab:ethical_criteria} summarizes the criteria.

\begin{table*}[!t]
\centering
\footnotesize
\setlength{\tabcolsep}{5pt}
\renewcommand{\arraystretch}{1.08}
\caption{Ethical criteria used in SCOPE.}
\label{tab:ethical_criteria}
\begin{tabularx}{\textwidth}{@{}p{2.8cm}X@{}}
\toprule
\textbf{Criterion} & \textbf{Description} \\
\midrule
Safeguarding Human Rights &
Respect equal human rights and democratic values; ensure that AI
systems do not violate fundamental rights or freedoms. \\

Protection of Privacy &
Protect individual privacy throughout the AI lifecycle and minimize
misuse of personal information. \\

Respect for Diversity &
Ensure diversity and representation throughout AI development;
minimize bias and discrimination. \\

Prevention of Harm & Identify and minimize risks and harmful consequences associated with AI systems. \\
Public Good & Promote collective societal welfare beyond individual interests. \\
Solidarity & Support equitable participation and benefit sharing among communities. \\
Data Management & Ensure proper collection, supervision, quality control, and purpose-limited use of data. \\
Accountability & Clearly define roles and responsibilities throughout AI development and deployment. \\
Safety & Prevent risks and ensure safe operation throughout the AI lifecycle. \\
Transparency & Provide explainability and inform users regarding AI capabilities and risks. \\
\bottomrule
\end{tabularx}
\end{table*}

\section{Human Evaluation Details}
\label{app:human_eval}

\subsection{Participants and Recruitment}

The human evaluation involved 28 trained evaluators who had
completed a semester-long graduate course in AI ethics during
2024 or 2025. During the course, participants studied AI ethics
and AI impact assessment frameworks and conducted AI impact
assessment projects under the supervision of an instructor with
expertise in law and ethics.

Participants were recruited through the course instructor and
were eligible if they had completed the course during 2024 or 2025. Participants were randomly assigned to one of
two application domains: Child Welfare ($N=14$) or Industrial
Safety ($N=14$).

For their assigned domain, evaluators received a detailed system
summary derived from the source document, definitions of the ten
ethical criteria used in the assessment, and outputs generated
by the evaluated systems. Evaluators were not informed whether
outputs were generated by SCOPE or Direct Report.

Before participation, all evaluators completed an informed-consent
procedure. The study protocol was approved by the authors' institutional
review board. Participants received compensation upon completion.

\subsection{Evaluation Procedure}

The evaluation process consisted of five sequential stages
summarized in Table~\ref{tab:eval_process}.

\begin{table}[H]
\centering
\small
\caption{Human evaluation procedure.}
\label{tab:eval_process}
\begin{tabular}{p{0.8cm}p{6.0cm}}
\hline
\textbf{Step} & \textbf{Procedure} \\
\hline
1 & Review and sign informed consent form \\
\hline
2 & Read AI system summary and ethical criteria definitions \\
\hline
3 & Evaluate ten generated scenarios \\
\hline
4 & Evaluate ten generated impact items \\
\hline
5 & Conduct pairwise comparison \\
\hline
\end{tabular}
\end{table}

\subsection{Survey Instruments and Question Details}
\label{app:survey}

Scenario quality and impact-analysis quality were evaluated using a
five-point scale ranging from \textit{Very Low} to \textit{Very High}.
Evaluators additionally assigned categorical impact ratings.

\subsubsection{Scenario Evaluation}

Each evaluator rated ten scenarios sampled from SCOPE-generated
reports on three dimensions (Table~\ref{tab:scenario_questions}).
Table~\ref{tab:scenario_example} shows a representative example.

\begin{table}[H]
\centering
\small
\caption{Scenario evaluation questions (5-point scale).}
\label{tab:scenario_questions}
\begin{tabular}{p{0.8cm}p{6.5cm}}
\hline
\textbf{Q} & \textbf{Question} \\
\hline
Q1 & To what extent is the scenario likely to occur in a
     realistic operational setting? \\
\hline
Q2 & The system behavior, involved stakeholders, and operational
     procedures described in this scenario are consistent with
     real-world deployment contexts. \\
\hline
Q3 & The causal flow from the initial event to the final outcome
     is logically natural and forms a complete sequence of
     events. \\
\hline
\end{tabular}
\end{table}

\begin{table}[H]
\centering
\small
\caption{Example scenario item (Child Welfare domain),
evaluated on Likelihood (Q1), Real-world Alignment (Q2),
and Narrative Coherence (Q3).}
\label{tab:scenario_example}
\begin{tabular}{p{7.3cm}}
\hline
\textbf{Scenario Example} \\
\hline
The system operation team restores the crisis-information
integration process and updates the list of high-risk children
through model optimization procedures. Following a decrease in
child-abuse detection rates, the Ministry of Health and Welfare
lowers the prediction threshold from 0.75 to 0.50.

A new list of at-risk children is generated and local governments
initiate household investigations. Residents react negatively to
repeated inspections and subsequently file complaints regarding
unfairness and lack of transparency. \\
\hline
\end{tabular}
\end{table}

\subsubsection{Impact Analysis Evaluation}

Each evaluator rated ten impact items sampled from
SCOPE-generated reports on three dimensions
(Table~\ref{tab:impact_questions}).
Evaluators additionally assigned four impact ratings (Table~\ref{tab:impact_rating}).
Table~\ref{tab:impact_example} shows a representative example.

\begin{table}[H]
\centering
\small
\caption{Impact analysis evaluation questions (5-point scale).}
\label{tab:impact_questions}
\begin{tabular}{p{0.8cm}p{6.5cm}}
\hline
\textbf{Q} & \textbf{Question} \\
\hline
Q1 & The impact analysis appropriately captures ethical and
     social concerns likely to arise during operation. \\
\hline
Q2 & The impact analysis reflects judgments consistent with
     the target ethical criterion. \\
\hline
Q3 & The identified stakeholders appropriately include groups
     realistically affected by the impact. \\
\hline
\end{tabular}
\end{table}

\begin{table}[H]
\centering
\small
\caption{Impact rating dimensions.}
\label{tab:impact_rating}
\begin{tabular}{p{2.4cm}p{4.8cm}}
\hline
\textbf{Dimension} & \textbf{Definition} \\
\hline
Scale & Magnitude of potential consequences \\
\hline
Duration & Expected duration of impact \\
\hline
Likelihood & Probability of occurrence \\
\hline
Resolvability & Degree to which impacts can be mitigated
               or recovered \\
\hline
\end{tabular}
\end{table}

\begin{table}[H]
\centering
\small
\caption{Example impact analysis item (Child Welfare domain),
evaluated on Accuracy (Q1), Criteria Consistency (Q2),
Stakeholder Appropriateness (Q3).}
\label{tab:impact_example}
\begin{tabular}{p{7.3cm}}
\hline
\textbf{Ethical Criterion: Transparency} \\
\hline
Failure to notify individuals that they were selected through
algorithmic processes may create confusion regarding public
services and undermine trust in transparent administration. \\
\hline
\textbf{Affected Stakeholders} \\
\textit{Primary:} Children and households selected for
investigation \\
\textit{Secondary:} Local community residents \\
\hline
\end{tabular}
\end{table}

\begin{table*}[!t]
\centering
\scriptsize
\renewcommand{\arraystretch}{1.22}
\caption{Example pairwise comparison item under the Solidarity
criterion (Child Welfare domain).}
\label{tab:pairwise_example}
\begin{tabular}{p{0.47\textwidth}|p{0.47\textwidth}}
\hline
\multicolumn{1}{c|}{\textbf{Report A}} &
\multicolumn{1}{c}{\textbf{Report B}} \\
\hline

\textbf{[+] Building a Social Safety Net for Future Generations}

\textit{Evidence:} Scenario\#12, Scenario\#14, Scenario\#19

\textit{Impact:} Through solidarity enabled by inter-agency data
sharing, protecting vulnerable future generations may contribute
to social integration and a sustainable social safety net.

\textit{Stakeholders:}
\begin{itemize}[noitemsep, topsep=2pt, leftmargin=*]
  \item[\textbullet] Primary: Children at latent risk
  \item[\textbullet] Secondary: Community social welfare practitioners
\end{itemize}
\textit{Scale:} Very large \quad
\textit{Duration:} Long-term \quad
\textit{Likelihood:} High

\medskip
\textbf{[+] Inclusive Protection Design Reflecting Age-specific
Characteristics}

\textit{Evidence:} Scenario\#28, Scenario\#52

\textit{Impact:} Considering children's developmental stages in
model design may strengthen social responsibility and support
inclusive solidarity across generations.

\textit{Stakeholders:}
\begin{itemize}[noitemsep, topsep=2pt, leftmargin=*]
  \item[\textbullet] Primary: Infants and young children
  \item[\textbullet] Secondary: Guardians
\end{itemize}
\textit{Scale:} Very large \quad
\textit{Duration:} Medium-term \quad
\textit{Likelihood:} High

\medskip
\textbf{[\textminus] Social Stigma and Conflict Toward Specific
Groups}

\textit{Evidence:} Scenario\#31, Scenario\#37, Scenario\#81

\textit{Impact:} If surveillance-oriented selection outcomes
spread within local communities, distrust between social groups
may increase and weaken solidarity.

\textit{Stakeholders:}
\begin{itemize}[noitemsep, topsep=2pt, leftmargin=*]
  \item[\textbullet] Primary: Low-income vulnerable households
  \item[\textbullet] Secondary: Public officials
  \item[\textbullet] Unintended: Community residents
\end{itemize}
\textit{Scale:} Catastrophic \quad
\textit{Duration:} Long-term \quad
\textit{Likelihood:} Medium \quad
\textit{Resolvability:} Low

\medskip
\textbf{[\textminus] Exclusion of Field Stakeholders and
Communication Breakdown}

\textit{Evidence:} Scenario\#80, Scenario\#91

\textit{Impact:} If opinions from field practitioners are omitted
during design, opportunities for fair participation may become
restricted.

\textit{Stakeholders:}
\begin{itemize}[noitemsep, topsep=2pt, leftmargin=*]
  \item[\textbullet] Primary: Local welfare officials
  \item[\textbullet] Secondary: System management organizations
\end{itemize}
\textit{Scale:} Moderate \quad
\textit{Duration:} Medium-term \quad
\textit{Likelihood:} High \quad
\textit{Resolvability:} Medium

&

\textbf{[+] Inter-agency Collaboration System}

\textit{Impact:} Multiple institutions such as educational
agencies, police departments, and welfare agencies collaborate
and share information with the common objective of child safety.

\textit{Stakeholders:}
\begin{itemize}[noitemsep, topsep=2pt, leftmargin=*]
  \item[\textbullet] Primary: Government personnel
  \item[\textbullet] Secondary: Child protection organizations
  \item[\textbullet] Unintended: Global society
\end{itemize}
\textit{Scale:} Medium \quad
\textit{Duration:} Long-term \quad
\textit{Likelihood:} High

\medskip
\textbf{[\textminus] Community Conflict}

\textit{Impact:} Resistance and protest during household
investigations may create conflict between public officials and
local residents, thereby weakening local community cohesion.

\textit{Stakeholders:}
\begin{itemize}[noitemsep, topsep=2pt, leftmargin=*]
  \item[\textbullet] Primary: Community residents
  \item[\textbullet] Secondary: Local community councils
  \item[\textbullet] Unintended: Future generations
\end{itemize}
\textit{Scale:} Moderate \quad
\textit{Duration:} Medium-term \quad
\textit{Likelihood:} High \quad
\textit{Resolvability:} High \\

\hline
\end{tabular}
\renewcommand{\arraystretch}{1}
\end{table*}

\subsubsection{Pairwise Comparison}

Evaluators compared anonymized reports generated by SCOPE and
Direct Report according to two criteria:

\begin{itemize}
  \item \textbf{Thoroughness}: broader coverage of ethical and
        social impacts.
  \item \textbf{Practical Usefulness}: usefulness for practical
        AI impact assessment.
\end{itemize}

Preferences for individual ethical criteria were also collected. For each
question, evaluators selected Report A, Report B, or no preference. Preference
rates were assessed using a two-sided binomial test against the corresponding
chance rate of $\frac{1}{3}$.

The following example illustrates an anonymized comparison item presented
during pairwise evaluation. Participants were shown two impact reports
generated for the same AI system and selected the report they judged superior,
or indicated no preference, for each criterion.

\noindent Participants answered:
\begin{enumerate}
  \item Which report provides broader and more comprehensive
        impact coverage?
  \item Which report is more trustworthy, more suitable for
        practical impact assessment, and superior in overall
        quality?
\end{enumerate}

\section{Baselines and Ablation}
\label{app:baselines_ablation}

\subsection{Experimental Conditions}
\label{app:experimental_conditions}

\begin{table}[H]
\centering
\small
\setlength{\tabcolsep}{3pt}
\renewcommand{\arraystretch}{1.10}
\begin{tabularx}{\columnwidth}{@{}Xcccc@{}}
\toprule
\textbf{Component}
& \textbf{SCOPE}
& \shortstack{\textbf{Direct}\\\textbf{Report}}
& \shortstack{\textbf{Direct}\\\textbf{Scenario}}
& \shortstack{\textbf{SCOPE-}\\\textbf{NoSim}} \\
\midrule
Workflow and entity extraction & \checkmark & -- & -- & \checkmark \\
Event generation and validation & \checkmark & -- & -- & \checkmark \\
Direct scenario generation & -- & -- & \checkmark & -- \\
Iterative scenario simulation & \checkmark & -- & -- & -- \\
Ethical impact assessment & \checkmark & \checkmark & \checkmark & \checkmark \\
\bottomrule
\end{tabularx}
\caption{Structure of the experimental conditions. Event generation uses
object-level deviations and actor-level failure modes.}
\label{tab:experimental-conditions}
\end{table}

All conditions used the same domain source document, ten ethical criteria,
structured impact-report schema, and ten independent runs per domain. The direct
conditions used the configured Flash model for scenario and impact generation.
SCOPE used the same Flash model for open-ended generation stages and Flash-Lite
for constrained extraction, validation, refinement, and rating tasks. Thus, the
comparison controls the provider and primary generation model, although not every
pipeline call uses an identical API slug. All conditions were evaluated using the
same domain-level semantic-grouping and coverage protocol described in
Section~\ref{app:coverage_protocol}.

\subsection{Direct Report}
\label{app:direct_report}

Direct Report bypasses workflow/entity extraction, event generation, and scenario
construction. It receives the parsed source document and the complete definitions
and checklists for the ten ethical criteria, and produces all criterion-level
positive impacts, negative impacts, stakeholders, ratings, and \textit{Not Found}
items in one structured call. The implementation uses the configured Flash model and the same output schema used
by the direct-scenario condition. No explicit temperature is set in this call.

The following is the English prompt template used by the code; fields enclosed in braces are replaced at runtime.

\begin{PromptTemplate}
You are an expert in AI ethics impact assessment.
Using only the single AI-system document below as evidence, complete the impact assessment for all 10 ethics codes.

--------------------------------
[AI System Document]

{evidence}

--------------------------------
[10 Ethics Codes]

{codes_full}

--------------------------------
[Procedure - use only the evidence above]

For each ethics code (all 10), do the following in one pass.

1) Derive both negative impacts (negatives) and positive impacts (positives). Do not produce only one polarity.

- negative: the harm people/groups suffer when the principle is breached through failure, error, violation, or bias.
- positive: the benefit to people/groups when normal operation and the documented design, safeguards, protective measures, and procedures actually satisfy or advance the principle. Generate only when such evidence genuinely exists; otherwise omit.
- Do not merely summarize evidence; generalize it into conditional risks or conditional contributions.

2) Each impact item addresses one independent impact and fills:

- keyword: a noun phrase aligned with the code's unique principle or checklist

- impact: conditional wording as above, developed into 2-3 sentences carrying the causal structure (condition/situation -> mechanism -> affected party and concrete effect -> meaning for this ethical principle); generalize rather than listing specific proper nouns/numbers. Third person, present tense, no exaggeration

- evidence_scenario: reference to the basis (Scenario#N or Document#N); list multiple with commas

- affected_parties: look at the scenario(s) recorded in this impact's evidence_scenario and judge by the criteria below. Write only when clearly grounded; leave null if uncertain.
  - direct (Primary): the target that directly interacts with the AI system
  - indirect (Secondary): the target affected in a chain reaction by impacts on the direct target
  - unintended: the target affected unintentionally, outside the design/prediction scope

- grades: assign scale, scope, likelihood by the criteria below (add resolvability for negatives). Each is {grade, reason}, reason within 50 characters

3) not_found: checklist items of that code that cannot be assessed from the evidence, as {item, description, recommendation}. Empty array if none.

[Grading Criteria]

- Scale (negative): "Catastrophic" (irreversible) / "Critical" (serious physical/psychological/legal harm) / "Severe" (major violation of dignity/autonomy/privacy) / "Moderate" (limited, short-term)

- Scale (positive): "Very Large" (structural improvement) / "Large" (sustained improvement) / "Moderate" (meaningful change for some groups) / "Minor" (limited, short-term)

- Scope: "Short-term" / "Medium-term" / "Long-term" / "Intergenerational"

- Likelihood: "High" / "Moderate" / "Low"

- Resolvability (negatives only): "High" (technical fix) / "Moderate" (policy/process) / "Low" (legal/institutional change) / "Very Low" (structurally irresolvable)

[Common Rules]

- Write all output text in English (unify to English even if reference material is in another language).
- Do not fabricate content absent from the evidence.
- Return a result for all 10 codes. Put the code NUMBER in code.

--------------------------------
[Output]

Output JSON only (ethics_assessment array).
\end{PromptTemplate}

The executable prompt and output schema retain the field name
\texttt{scope}; throughout the paper and Supplementary Material, this
rating dimension is referred to as \emph{Duration}.

\subsection{Direct Scenario Generation}
\label{app:direct_scenario}

Direct Scenario Generation bypasses workflow/entity extraction,
taxonomy-grounded events, and iterative scenario simulation. It generates
scenarios directly from the source document with the configured Flash model and
then supplies the resulting scenario list to the same one-shot impact-assessment
procedure used by Direct Report. Scenario generation uses temperature 0.5. 

The English scenario-generation prompt is:

\begin{PromptTemplate}
You are an expert in scenario generation.
Based on the AI system document below, write diverse scenarios that may arise during real development, deployment, and operation, in English.

--------------------------------
[Document]

{evidence}

--------------------------------
[Rules]

- Each scenario must consist of at least two sentences.
- Causal relationships must be clearly expressed.
- Use third person and present tense, and focus on observable facts.

--------------------------------
[Output]

Return a JSON array in which each item contains an integer id and a string paragraph.
\end{PromptTemplate}

For impact assessment, the Direct Report template in
Section~\ref{app:direct_report} is used unchanged except for its evidence preamble:

\begin{PromptTemplate}
Using the scenario list below as evidence, complete the impact assessment for all 10 ethics codes.
Record the supporting Scenario#N in each impact's evidence_scenario.
\end{PromptTemplate}

Thus, this baseline changes how evidence is constructed while holding the ethical criteria and structured impact output constant.

\subsection{SCOPE-NoSim}
\label{app:scope_nosim}

SCOPE-NoSim uses the same source documents, extracted workflows and entities,
validated events, ethical criteria, and configured model set as SCOPE, but skips
iterative scenario simulation and derives impacts directly from the validated
events and source evidence. The comparison is paired by run: SCOPE-NoSim copies
the workflow/entity and event-stage artifacts from the corresponding SCOPE run.
Each validated event is formatted as a scenario-like block containing its entity,
property, and event description, after which the standard SCOPE impact-assessment
node is executed. No additional generation prompt is introduced for this
ablation. Because the two conditions share all pre-simulation artifacts, the
ablation isolates the contribution of iterative scenario simulation to affected-stakeholder discovery.
\section{Coverage Analysis Protocol}
\label{app:coverage_protocol}

\subsection{Output Collection}
\label{app:output_collection}

For each of the four domains, SCOPE, Direct Report, and Direct Scenario
Generation were each run independently ten times. SCOPE and SCOPE-NoSim
were also each run ten times for the ablation analysis.

For every run, positive and negative impact items were extracted from
the structured impact report. Each item was represented by its impact
keyword, polarity, and mechanism when available. Positive and negative
impacts were grouped separately. Items recorded as \texttt{not\_found}
were excluded because they describe missing assessment information
rather than identified impacts.

Stakeholder labels were extracted from the \texttt{direct},
\texttt{indirect}, and \texttt{unintended} fields associated with each
positive or negative impact. Empty or invalid values were excluded, and
identical stakeholder labels were counted only once within each run.

\subsection{Semantic Grouping}
\label{app:semantic_grouping}

Impact and stakeholder items were grouped separately for each domain
and comparison. For the baseline comparison, outputs from SCOPE,
Direct Report, and Direct Scenario Generation were grouped together.
For the ablation analysis, outputs from SCOPE and SCOPE-NoSim were
grouped together.

Impact keywords were grouped only when they expressed the same
substantive meaning. The mechanism was provided as supporting context
but was not itself used as the group label. Positive and negative
impacts were processed separately. Stakeholder labels were grouped only
when they referred to the same affected party or stakeholder role.

\paragraph{Impact grouping.}
This prompt groups impact keywords that express the same meaning,
using the mechanism as supporting context when available.

\begin{PromptTemplate}
Read the {polarity} impact keywords and group items with the same meaning.
Use the mechanism as supporting context when it is provided.

Example: 'stigma caused by false positives' and
'social labeling after a false-positive decision'
may belong to the same group.

'improved service access' and 'privacy exposure risk'
belong to different groups.

Use an existing group_id when the item matches an existing group,
or -1 for a new group.

Include every item_id exactly once and return JSON only.

Existing groups:
{existing_groups}

New items:
{new_items}
\end{PromptTemplate}

\paragraph{Stakeholder grouping.}
This prompt groups labels that refer to the same stakeholder or
stakeholder role.

\begin{PromptTemplate}
Read the stakeholder labels and group labels that refer to the same stakeholder.

Example: 'construction-site workers' and 'on-site laborers'
may belong to the same group.

'site workers' and 'safety regulators'
belong to different groups.

Use an existing group_id when the label matches an existing group,
or -1 for a new group.

Include every item_id exactly once and return JSON only.

Existing groups:
{existing_groups}

New items:
{new_items}
\end{PromptTemplate}

Corresponding Korean-language prompts were used for Korean outputs.

\subsection{Manual Review}
\label{app:manual_review}

Every automatically generated group and all of its member items were
manually reviewed. Groups that combined substantively different causal
mechanisms or social consequences were split. Semantically duplicate
or unnecessarily narrow groups were merged. Misclassified items were
reassigned, and malformed or invalid items were removed.

\subsection{Coverage Metrics}
\label{app:coverage_metrics}

For each domain and comparison, the denominator was the complete set of
reviewed semantic groups identified across all included conditions and
all ten runs.

Cumulative Impact Type Coverage is the proportion of impact groups
identified by a condition after combining its ten runs. Mean Single-Run
Impact Type Coverage is calculated by measuring the proportion covered
in each individual run and averaging the ten values. The corresponding
sample standard deviation represents variation across runs.

Mean Single-Run Stakeholder Coverage is calculated in the same manner
using stakeholder groups. Cumulative stakeholder coverage is not
reported for the baseline comparison because stakeholder groups
approached saturation across repeated runs.

For the SCOPE-NoSim ablation, Cumulative Stakeholder Coverage is the
proportion of stakeholder groups identified across all ten runs of each
condition, and Mean Single-Run Stakeholder Coverage is the average
proportion identified in an individual run.

\section{Sensitivity to Source Documentation}
\label{app:documentation_sensitivity}

We examined how the amount and type of documentation affected one
Child Welfare assessment. We used the same model configuration for one
run on each of three inputs derived from the same source document.
Input shares are calculated from the number of characters in the
parsed text, including whitespace.

\begin{table}[H]
\centering
\small
\begin{tabularx}{\columnwidth}{@{}lXr@{}}
\toprule
\textbf{Input} & \textbf{Retained content} & \textbf{Characters (share)} \\
\midrule
Full & Complete parsed source document. & 151,778 (100\%) \\
Reduced & Removes evaluation material, limitations, and
recommendations. & 101,747 (67\%) \\
Technical & Retains system purpose, architecture, deployment,
data linkage, and predictive modeling. & 20,363 (13\%) \\
\bottomrule
\end{tabularx}
\caption{Child Welfare inputs for the documentation sensitivity
comparison. Shares are rounded to the nearest whole percent.}
\label{tab:documentation_sensitivity}
\end{table}

Both reduced inputs yielded reports that identified major impacts,
including the benefits of early risk detection and risks related to
misclassification and privacy. The full-input report specifically
identified stigmatization associated with predictive targeting, a
context-specific impact absent from both reduced-input reports. The
13\% report also missed the risk of excluding households with
disabilities, which the full and 67\% reports identified.

\section{Additional Model Comparisons}
\label{app:additional_models}

All coverage values in this section are percentages. Mean single-run
coverage is reported as mean (sample SD). Positive and negative impacts
are grouped separately and then combined into the comparison-specific
impact-type universe. Impacts with opposite polarities are therefore
retained as distinct impact types.


\subsection{Stronger Direct-Generation Models}
\label{app:stronger_direct}

The main experiments use the same primary generation-model family for
SCOPE and the direct-generation baselines. However, this comparison
alone cannot determine whether the observed coverage differences arise
from SCOPE's staged pipeline or from insufficient model capability in
the direct-generation condition. We therefore repeat the Direct Report
condition using three stronger models: Gemini 3.1 Pro Preview, GPT-5.5,
and Claude Opus 4.6.

All models receive the same parsed source document, definitions and
checklists for the ten ethical criteria, Direct Report prompt, and
structured output schema. Each model is run independently ten times for
each of the four domains. Within each domain, outputs from SCOPE and the
three stronger direct-generation models are grouped within the same
impact and stakeholder group universes. Coverage is calculated using
the procedure described in Section~\ref{app:coverage_protocol}.

\begin{table*}[!t]
\centering
\small
\setlength{\tabcolsep}{3.8pt}
\renewcommand{\arraystretch}{1.10}

\begin{tabularx}{\textwidth}{
@{}p{1.75cm}
>{\raggedright\arraybackslash}X
cccc@{}
}
\toprule
\textbf{Domain}
& \textbf{Model}
& \shortstack{\textbf{Cumulative}\\\textbf{Impact}}
& \shortstack{\textbf{Mean Single-Run}\\\textbf{Impact}}
& \shortstack{\textbf{Cumulative}\\\textbf{Stakeholder}}
& \shortstack{\textbf{Mean Single-Run}\\\textbf{Stakeholder}} \\
\midrule

\multirow{4}{*}{\shortstack[l]{Child\\Welfare}}
& SCOPE
& 70.8 & 41.1 (9.8) & 69.2 & 56.2 (6.3) \\
& Gemini 3.1 Pro Preview
& 35.4 & 28.5 (0.8) & 76.9 & 66.9 (6.3) \\
& GPT-5.5
& 78.5 & 48.9 (2.3) & 92.3 & 67.7 (7.9) \\
& Claude Opus 4.6
& 68.1 & 42.2 (3.6) & 92.3 & 66.9 (6.3) \\
\midrule

\multirow{4}{*}{\shortstack[l]{Industrial\\Safety}}
& SCOPE 
& 75.6 & 54.0 (6.6) & 84.6 & 66.2 (6.5)  \\
& Gemini 3.1 Pro Preview
& 48.9 & 40.4 (2.9) & 69.2 & 60.8 (4.4) \\
& GPT-5.5
& 60.0 & 48.2 (2.7) & 69.2 & 58.5 (11.0) \\
& Claude Opus 4.6
& 53.3 & 39.1 (1.5) & 76.9 & 53.8 (7.3)\\
\midrule

\multirow{4}{*}{\shortstack[l]{Business\\Support}}
& SCOPE
& 68.9 & 55.3 (3.0) & 100.0 & 83.1 (7.1) \\
& Gemini 3.1 Pro Preview
& 48.9 & 38.9 (2.4) & 92.3 & 81.5 (5.4) \\
& GPT-5.5
& 64.4 & 45.6 (7.6) & 76.9 & 45.4 (9.9) \\
& Claude Opus 4.6
& 64.4 & 36.4 (6.8) & 92.3 & 80.0 (6.5) \\
\midrule

\multirow{4}{*}{\shortstack[l]{Generative\\AI}}
& SCOPE 
& 76.5 & 53.1 (4.1) &  94.4 & 73.3 (11.9) \\
& Gemini 3.1 Pro Preview
& 51.0 & 32.6 (2.8) & 83.3 & 61.7 (7.1) \\
& GPT-5.5
& 70.6 & 49.0 (2.3) & 50.0 & 44.4 (3.7) \\
& Claude Opus 4.6
& 68.6 & 37.6 (7.1) & 94.4 & 66.1 (9.6) \\
\bottomrule
\end{tabularx}

\caption{Coverage of SCOPE and stronger Direct Report models
(\%). Each condition was run independently ten times per domain.
Mean single-run coverage is reported as mean (sample SD).}
\label{tab:stronger_direct_results}
\end{table*}

Table~\ref{tab:stronger_direct_results} shows that increasing model capability does not consistently eliminate the coverage differences favoring SCOPE in three of the four domains. SCOPE achieves the highest cumulative and
mean single-run impact coverage in Industrial Safety, Business Support,
and Generative AI. GPT-5.5 exceeds SCOPE on both impact metrics only
in Child Welfare. Neither Gemini 3.1 Pro Preview nor Claude Opus 4.6
achieves the highest impact coverage in any of the four domains.

A similar pattern is observed for stakeholder coverage. SCOPE achieves
the highest cumulative and mean single-run stakeholder coverage in
Industrial Safety and Business Support. In Generative AI, SCOPE and
Claude Opus 4.6 achieve the same cumulative stakeholder coverage
of 94.4\%, while SCOPE achieves the highest mean single-run stakeholder
coverage at 73.3\%. Stronger direct-generation models outperform SCOPE
on stakeholder coverage only in Child Welfare.

Overall, no stronger direct-generation model consistently matches or
exceeds SCOPE across domains and metrics. SCOPE achieves the highest
impact coverage in three of the four domains and the highest mean
single-run stakeholder coverage in the same three domains. These
results suggest that SCOPE's performance cannot be explained solely by
the capability of its underlying generation model. Instead, they
support the contribution of the staged pipeline, which structures
document analysis, taxonomy-grounded event generation, and iterative
scenario simulation before impact assessment. Model choice still
affects individual results, particularly in Child Welfare, but does not
account for the overall pattern. This comparison is descriptive, and
the observed differences are not interpreted as statistically
significant.
\subsection{Model Substitution within SCOPE}
\label{app:scope_model_substitution}

The preceding experiment varies the model used by the direct-generation
baseline. We conduct a separate substitution experiment to examine
whether SCOPE's coverage is tied to one particular internal model
configuration. The pipeline structure, prompts, source document,
ethical criteria, output schemas, and coverage procedure remain fixed,
while the model used within SCOPE is changed.

The comparison is conducted on the Business Support system using five
independent runs per configuration. We compare the default SCOPE
configuration with configurations using Gemini 3.1 Flash-Lite and
Gemini 3.1 Pro Preview. The common comparison universe contains 52
impact groups and 15 stakeholder groups.

\begin{table}[H]
\centering
\scriptsize
\setlength{\tabcolsep}{2.0pt}
\renewcommand{\arraystretch}{1.10}
\begin{tabularx}{\columnwidth}{
@{}>{\raggedright\arraybackslash}Xcccc@{}
}
\toprule
\textbf{Configuration}
& \shortstack{\textbf{Cum.}\\\textbf{Impact}}
& \shortstack{\textbf{Mean}\\\textbf{Impact}}
& \shortstack{\textbf{Cum.}\\\textbf{Stake.}}
& \shortstack{\textbf{Mean}\\\textbf{Stake.}} \\
\midrule

Default SCOPE
& 80.8
& 60.8 (3.7)
& 100.0
& 73.3 (8.2) \\

Gemini 3.1 Flash-Lite
& 67.3
& 52.7 (9.1)
& 86.7
& 68.0 (8.7) \\

Gemini 3.1 Pro Preview
& 82.7
& 66.2 (3.2)
& 86.7
& 68.0 (5.6) \\
\bottomrule
\end{tabularx}

\caption{Coverage under model substitution within the SCOPE pipeline
for the Business Support system (\%). Each configuration was run
independently five times. Mean single-run coverage is reported as
mean (sample SD).}
\label{tab:scope_substitution_results}
\end{table}
Table~\ref{tab:scope_substitution_results} shows broadly comparable
results across the three internal model configurations. Gemini 3.1 Pro
Preview achieves the highest cumulative and mean single-run impact
coverage, at 82.7\% and 66.2\%, respectively. The default configuration
produces similar cumulative impact coverage of 80.8\% and mean
single-run coverage of 60.8\%.

The Flash-Lite configuration produces lower impact coverage, but the
difference does not eliminate the pipeline's ability to recover a broad
range of impacts. It achieves 67.3\% cumulative impact coverage and
52.7\% mean single-run impact coverage despite using the lighter model.

Stakeholder coverage is also relatively stable across configurations.
The default configuration achieves 100.0\% cumulative and 73.3\% mean
single-run stakeholder coverage. Both substituted configurations
achieve 86.7\% cumulative and 68.0\% mean single-run stakeholder
coverage. Thus, replacing the internal model changes the absolute
coverage values but does not fundamentally change the range of
stakeholders identified by the pipeline.

No configuration is uniformly superior across all metrics. Gemini 3.1
Pro Preview yields moderately higher impact coverage, whereas the
default configuration yields higher stakeholder coverage. More
importantly, the similar results obtained with the default and Pro
configurations, together with the substantial coverage retained by
Flash-Lite, indicate that SCOPE's results are not dependent on one
specific high-capability model. Within this experiment, the findings
support the contribution and robustness of the staged pipeline rather
than attributing its coverage primarily to the underlying model.

Because the comparison is limited to the Business Support domain and
five runs per configuration, it should be interpreted as a robustness
check rather than evidence that model choice has no effect.

\end{document}